\documentclass[11pt]{article}
\usepackage[T1]{fontenc}
\usepackage[margin=1.04in]{geometry}
\usepackage{amsmath,amssymb,amsthm,mathtools}
\usepackage[hidelinks]{hyperref}
\newtheorem{theorem}{Theorem}[section]
\newtheorem{proposition}[theorem]{Proposition}
\newtheorem{lemma}[theorem]{Lemma}
\newtheorem{corollary}[theorem]{Corollary}
\theoremstyle{remark}
\newtheorem{remark}[theorem]{Remark}
\numberwithin{equation}{section}
\allowdisplaybreaks[2]
\title{Support Transitions and the High-Amplitude Counting Law\\
for the Peak-Constrained Scalar Gaussian Channel}
\author{Luyao Fan\textsuperscript{1}, Jiayang Zou\textsuperscript{2}, Jiayang Gao\textsuperscript{1}, and Jia Wang\textsuperscript{1}\\[0.5ex]
\small \textsuperscript{1}Shanghai Jiao Tong University, Shanghai, China; \texttt{\char123 fanluyao, gjy0515, jiawang\char125 @sjtu.edu.cn}\\
\small \textsuperscript{2}Stanford University, Stanford, CA, USA; \texttt{jyangzou@stanford.edu}}

\date{}

\begin{document}
\maketitle

\begin{abstract}
Let \(N(A)\) count the positive-mass atoms of the capacity-achieving input for a scalar Gaussian channel with unit noise variance and peak amplitude \(A\). We prove that \(N(A)\) increases by one at each of a unique sequence of thresholds tending to infinity: an atom appears at the origin when the previous count is even, and the central atom splits into a symmetric pair when it is odd. Capacity is continuously differentiable across each threshold and its second derivative jumps upward. We also establish the exact high-amplitude counting law
\[
 N(A)\sim \frac32\left(\frac{3}{16\pi^2}\right)^{1/3} A^{4/3},
\]
together with the limiting macroscopic density of support points as a function of distance from the amplitude boundary. A Gaussian quadrature estimate controls local crowding, and the value and derivative contact conditions at occupied points then constrain the slope of this density through a localized Fourier identity. Finally, shifting the normalized optimizers to the boundary, we prove convergence to a unique half-line equilibrium measure \(\mu_\infty\) whose boundary excess \(\alpha_*\) governs the entire algebraic expansion of capacity:
\[
 C(A)=\log\!\left(\frac{2(A+\alpha_*)}{\sqrt{2\pi e}}\right)
      +O\!\left(e^{-c A^{2/3}}\right)
\]
for an absolute constant \(c>0\). All results hold for the exact Shannon optimizer.
\end{abstract}

\tableofcontents

\section{The channel and the main theorems}
Let \(Y=X+Z\) with \(Z\sim\mathcal N(0,1)\) independent of \(X\). Write \(I_A=[-A,A]\), \(A>0\), and let \(\phi_\sigma\) denote the centered Gaussian density of standard deviation \(\sigma\). Put \(\phi=\phi_1\), \(\Phi(y)=\int_{-\infty}^y\phi(t)\,dt\), \(Hh=\phi*h\), and \(d\gamma(y)=\phi(y)\,dy\). For an input law \(P\) on \(I_A\), write \(f_P=HP\). In nats the information and capacity are
\[
 I(P)=h(f_P)-h(\phi),\qquad C(A)=\sup_{P\in\mathcal P(I_A)} I(P).
\]
We write \(P_A\) for the maximizer, \(f_A=HP_A\), and \(N(A)=|\operatorname{supp}P_A|\). The normalization corresponds to peak signal-to-noise ratio \(A^2\). A point at which the optimality inequality is tight enters this count only if it has positive mass.

\begin{theorem}[Support transitions]\label{thm:staircase}
There are unique thresholds \(0=a_1<a_2<a_3<\cdots\), tending to infinity, such that for every \(n\ge2\),
\[
             N(A)=n\quad\Longleftrightarrow\quad a_{n-1}<A\le a_n .
\]
On each open phase the ordered locations, their masses, and capacity are real analytic in \(A\). At \(a_n\) with \(n\) even, zero is an unoccupied contact and acquires positive mass to its right. At \(a_n\) with \(n\) odd, the occupied central atom splits into a symmetric pair to its right. The function \(C\) is continuously differentiable for \(A>0\) and \(C''(a_n+)>C''(a_n-)\) at every threshold, where the one-sided values are taken along the adjacent phases.
\end{theorem}

\begin{theorem}[Counting law and local profile]\label{thm:count}
Set \(c_*=(3/(16\pi^2))^{1/3}\). For the positive support points define the measure on \([0,1]\)
\[
 \rho_A=A^{-4/3}\!\!\sum_{\substack{x\in\operatorname{supp}P_A\\x>0}}
                  \delta_{\,1-x/A}.
\]
As \(A\to\infty\), including along threshold sequences,
\[
 \rho_A\ \Longrightarrow\ p(d)\,\mathrm{d}d,\qquad p(d)=c_*d^{1/3},\qquad
 \frac{N(A)}{A^{4/3}}\longrightarrow\frac32c_*
                 =0.400244249832\ldots .
\]
If occupied \(x=x(A)>0\) have \(1-x/A\to d\in(0,1)\), write \(s=A-x\). Either adjacent spacing \(g\) and the mass of \(x\) satisfy
\[
 g\sim \frac{1}{c_*s^{1/3}},\qquad
 P_A(\{x\})\sim\frac{1}{2A c_*s^{1/3}}.
\]
\end{theorem}

\begin{theorem}[Half-line equilibrium and all-order capacity asymptotics]
\label{thm:capacity}
Recall \(M_A=e^{h(f_A)}\) and \(\mu_A=M_A P_A\), and define the boundary-shifted measure \(\tilde\mu_A(E)=\mu_A(A-E)\) on \([0,2A]\), with \(F_A=H\tilde\mu_A\) and \(U_A=H\log F_A\). There exists a unique positive Radon measure \(\mu_\infty\) supported on \([0,\infty)\) with uniformly bounded mass on unit intervals such that \(F_\infty=H\mu_\infty\) and \(U_\infty=H\log F_\infty\) satisfy \(F_\infty(y)\le C e^{-y^2/2}\) for \(y<0\), \(F_\infty-1\in L^1([0,\infty))\) (in fact \(|F_\infty(y)-1|\le C e^{-c_0 y^{2/3}}\) for \(y\ge0\)), and the half-line optimality conditions \(U_\infty(s)\ge0\) on \([0,\infty)\) with \(U_\infty=0\) on \(\operatorname{supp}\mu_\infty\). As \(A\to\infty\), \(\tilde\mu_A\) converges vaguely to \(\mu_\infty\) and \(F_A\to F_\infty\), \(U_A\to U_\infty\) in \(C^\infty_{\mathrm{loc}}(\mathbb R)\). The limit \(\mu_\infty\) is purely atomic with infinite discrete support \(0=s_0<s_1<s_2<\cdots\to\infty\) and satisfies the exact boundary-layer sum rule
\[
 \mu_\infty(\{0\})\,U_\infty'(0)=1 .
\]
Define the universal boundary excess length
\[
 \alpha_*=\int_{-\infty}^0 F_\infty(y)\,dy
         +\int_0^\infty\bigl(F_\infty(y)-1\bigr)\,dy .
\]
Equivalently, \(\mu_\infty\) is the unique minimizer of the convex half-line entropy functional
\[
 \mathcal B(\mu)=\int_0^\infty\bigl(F\log F-F+1\bigr)\,dy
                 +\int_{-\infty}^0\bigl(F\log F-F\bigr)\,dy
 \qquad(F=H\mu)
\]
over positive Radon measures \(\mu\) on \([0,\infty)\) with uniformly bounded mass on unit intervals and \(\int_0^\infty(F\log F-F+1)\,dy<\infty\), and \(\alpha_*=-\mathcal B(\mu_\infty)=-\min_\mu\mathcal B(\mu)\). Then there exist absolute constants \(c,c'>0\) such that as \(A\to\infty\),
\[
 M_A=2(A+\alpha_*)+O\!\left(e^{-c A^{2/3}}\right),\qquad
 C(A)=\log\!\left(\frac{2(A+\alpha_*)}{\sqrt{2\pi e}}\right)
      +O\!\left(e^{-c A^{2/3}}\right),
\]
and for the derivatives,
\[
 M_A'=2+O\!\left(e^{-c' A^{2/3}}\right),\qquad
 C'(A)=\frac{1}{A+\alpha_*}+O\!\left(e^{-c' A^{2/3}}\right).
\]
Moreover, \(\alpha_*\) satisfies the explicit bounds
\[
 0<\alpha_{\mathrm{unif}}<\alpha_*\le\sqrt{\frac{\pi e}{2}},\qquad
 \alpha_{\mathrm{unif}}=-\int_{-\infty}^\infty\Phi(y)\log\Phi(y)\,dy .
\]
\end{theorem}

The first theorem characterizes each threshold implicitly through the stationarity equations of the preceding phase together with a single central equality. The second yields \(a_n\sim(2n/(3c_*))^{3/4}\), since \(N(a_n)=n\). Note that our high-amplitude analysis in Sections~\ref{sec:seed}--\ref{rate:section} directly establishes Theorem~\ref{thm:count} along all odd-count amplitudes (as well as the universal lower bound \(p(d)\ge c_*d^{1/3}\) along all sequences), while the passage to even \(N(A)\) invokes the monotone staircase of Theorem~\ref{thm:staircase}. The local spacing assertion concerns depths in the open interval \(0<d<1\). Theorem~\ref{thm:capacity} shows that every algebraic term in the expansion of \(C(A)\) in inverse powers of \(A\) is generated by the single constant \(\alpha_*\) via \(\log(1+\alpha_*/A)\), while all finite-\(A\) boundary-interaction corrections to \(C(A)\) and \(C'(A)\) are stretched-exponentially small (the second-derivative jumps at \(a_n\) are likewise conjectured to decay stretched-exponentially; see Remark~\ref{cap:rem-np}). Determining an exact integer count at finite \(A\) still requires locating its phase.

\paragraph{Related work.} Smith proved that the capacity-achieving input under a peak-amplitude constraint is unique and finitely discrete \cite{smith}. Subsequent work extended discreteness beyond Gaussian noise \cite{tchamkerten}, studied structural properties of optimal inputs in quadrature, conditionally Gaussian, vector, and MIMO channels \cite{shamai-bar-david,chan-hranilovic-kschischang,rassouli-clerckx,dytso-al-poor-shamai,dytso-goldenbaum-poor-shamai}, and developed characterization and computation methods \cite{huang-meyn}, building on earlier numerical methods for continuous-input channels \cite{chang-davisson}. On the evolution of the optimal support with amplitude, Sharma and Shamai studied the first transition points and identified the binary-to-ternary threshold \cite{sharma-shamai}; Barletta and Dytso established local persistence of support atoms away from zero and classified the possible central support changes \cite{barletta-dytso}; and Liu, Xu, and Xu certified the first three scalar transitions and quantified their second-order capacity behavior \cite{liu-xu-xu}. Theorem~\ref{thm:staircase} resolves the crossing direction at every threshold as the amplitude increases, establishing global monotonicity of the support size.

In the high-amplitude regime, Dytso, Yagli, Poor, and Shamai derived a quadratic upper bound of order \(A^2\) on the support cardinality \cite{dytso-etal}, while Wang, Barletta, and Dytso obtained a lower bound of order \(A\sqrt{\log A}\) ruling out linear growth \cite{wang-etal}. On the heuristic side, Mattingly and coauthors and the scaling analysis of Abbott and Machta predicted the \(A^{4/3}\) exponent for discrete optimal priors in the Gaussian setting \cite{mattingly,abbott-machta}. Recently, Firdaus, Barletta, and Dytso proved a rigorous \(A^{4/3}\) lower bound on the support cardinality via weighted exponential flatness, localized Toeplitz moment matrices, and Gaussian deconvolution \cite{firdaus-barletta-dytso}, and in concurrent independent work Li established the exact \(A^{4/3}\) asymptotic counting law with the same prefactor \(\tfrac32 c_*\) for all amplitudes via Gaussian heat flow, as well as matching density, spacing, and mass profiles along saturated amplitudes \cite[Theorem~1 and Corollaries~1--2]{li-2026}. Here saturation means that the derivative of the optimal output density has exactly \(2N(A)-1\) real zeros, all simple. A related but distinct problem is the minimum support size of inputs achieving capacity to within a prescribed tolerance, studied by Barletta and Dytso \cite{barletta-dytso-epsilon} using finite Gaussian-mixture approximation results of Ma, Wu, and Yang \cite{ma-wu-yang}. Those bounds concern near-optimal inputs rather than the support of the exact maximizer. Theorem~\ref{thm:count} identifies the exact prefactor \(\tfrac32 c_*\approx 0.400244\), the limiting macroscopic density, and the local spacing and mass profiles directly from the exact KKT contact conditions, without assuming a lattice ansatz or restricting the subsequential profiles.

For capacity itself, classical bounds such as McKellips' upper bound \cite{mckellips} and its refinements \cite{thangaraj-etal} determine the leading term \(\log(2A/\sqrt{2\pi e})\) up to \(O(1/A)\), while related work on discrete reference priors and boundary-driven low-noise scaling includes Zhang \cite{zhang1994} and Abbott and Machta \cite{abbott-machta}; the I-MMSE identity of Guo, Shamai, and Verd\'u \cite{guo-shamai-verdu} relates the amplitude derivative for a fixed normalized input to its estimation error. Theorem~\ref{thm:capacity} establishes uniqueness of \(\mu_\infty\), pins down the exact all-order algebraic expansion via \(\alpha_*\), and bounds the remainder by \(O(e^{-c A^{2/3}})\).

\paragraph{Optimality and normalization.} For any trial law \(P\) define the divergence of an individual channel row by
\[
 j_P(x)=D\bigl(\phi(\,\cdot-x)\,\|\,f_P\bigr)
       =-h(\phi)-(H\log f_P)(x).
\]
Weak compactness of \(\mathcal P(I_A)\) and continuity of output entropy give existence. For the latter, the common bounds \(\phi(|y|+A)\le f_P(y)\le \phi((|y|-A)_+)\) give an integrable dominator for \(f_P\log f_P\). Strict concavity of entropy and injectivity of Gaussian convolution give uniqueness. Reflection symmetry then makes \(P_A\) even. The same domination permits differentiation along a mixture, giving \(\int j_P\,d(Q-P)\) as the first variation in a probability direction \(Q-P\). Consequently optimality is equivalent to
\[
 j_P(x)\le I(P)\quad(x\in I_A),\qquad
 j_P(x)=I(P)\quad(x\in\operatorname{supp}P).
\]
The equality follows from continuity and \(\int j_P\,dP=I(P)\). We use the same contact conditions for all three theorems. For the high-amplitude argument write
\begin{equation}\label{eq:normalization}
 M_A=e^{h(f_A)},\quad \mu_A=M_AP_A,\quad
 \nu_A=\mu_A-dx,\quad
 F=H\mu_A=1+\delta,\quad U=H\log F=C(A)-j_{P_A}.
\end{equation}
Thus \(U\ge0\) on \(I_A\), \(U=0\) at each atom, and \(U'=0\) at each interior atom. Any unindexed \(\mu,\nu\) in the high-amplitude argument refer to \(\mu_A,\nu_A\).

Section~\ref{sec:phases} proves the crossing direction by following the linearized contact equations from a kernel interpolation problem to the physical derivative with respect to \(A\). Sections~\ref{sec:seed} and~\ref{geo:sec} obtain compactness of the rescaled counting measures and a constraint on their densities. In Section~\ref{rate:section}, a second use of the contact equations fixes the limiting density through its lower supporting slopes. Finally, Section~\ref{sec:capacity} establishes the half-line equilibrium and proves Theorem~\ref{thm:capacity}.

\section{The support staircase}
\label{sec:phases}

\subsection{Contact conditions and a zero count}

Write $\ell_x(y)=\exp(xy-x^2/2)$ and $q(y)=\int\ell_x(y)\,dP(x)$, so that the output density is $\phi q$ and $d\gamma(y)=\phi(y)\,dy$. The row divergence and its first derivative in the test location are
\begin{align}
 j_P(x)&=\frac{x^2}{2}-\int\ell_x(y)\log q(y)\,d\gamma(y),\nonumber\\
 j_P'(x)&=x-\mathbb E\big[m(x+Z)\big],
 &m(y)&=q'(y)/q(y)=\mathbb E[X\mid Y=y].
 \label{ph:row}
\end{align}
The first formula extends to an entire function of $x$ since $|\log q(y)|\le A|y|+A^2/2$ on the real axis. The second follows by differentiating the Gaussian translation, or by integration by parts. For later use, set
\[
 K(x,z)=\int\frac{\ell_x(y)\ell_z(y)}{q(y)}\,d\gamma(y).
\]
A perturbation of the input changes $j_P(x)$ by the negative of its integral against $K(x,\cdot)$ to first order. Two identities at this fixed input are
\begin{equation}
 \int K(x,z)\,dP(z)=1,\qquad
 \int \partial_z K(x,z)\,dP(z)=j_P'(x).
 \label{ph:translation}
\end{equation}
The second follows by substituting $\partial_z\ell_z=(y-z)\ell_z$ and using $\int y\ell_x\,d\gamma=x$.

A nonconstant binary input gives positive information, so $P_A$ is nondegenerate. For a nondegenerate input with rightmost support point $b$, one has $m(y)<b$ for every $y$, hence $j_P'(b)>0$ and $j_P'(x)>0$ for $x>b$. The contact conditions force $b=A$. The level set $j_{P_A}=C(A)$ in $[-A,A]$ is finite by analyticity and nonconstancy. This proves finite support and occupation of both endpoints without an a priori bound on the number of atoms.

For a finite input with distinct nodes $x_i$ and positive masses $p_i$, the real zeros of $j_P'$ obey a sharper constraint. Indeed, $j_P'(x)$ is the Gaussian transform $\int\ell_x \varphi\,d\gamma$ of the source
\[
 \varphi(y)=\frac{\sum_i p_i(y-x_i)\ell_{x_i}(y)}{q(y)} .
\]
A nonzero exponential polynomial $\sum_i e^{x_i y}P_i(y)$ has at most $\sum_i(1+\deg P_i)-1$ real zeros with multiplicity. To see this, divide by the first exponential, differentiate $1+\deg P_1$ times and apply Rolle's theorem and induction.

We record the multiplicity form of the variation-diminishing estimate \cite{karlin} used below. For real analytic $\varphi$ with $v$ sign changes and at most polynomial growth, $\int\ell_x \varphi\,d\gamma$ has at most $v$ real zeros with multiplicity, unless $\varphi$ vanishes identically. If there were $v+1$ zero conditions, including successive derivative conditions at a multiple zero, $\varphi$ would be orthogonal in $L^2(\gamma)$ to a space of dimension $v+1$ spanned by $y^j e^{xy}$ at those locations and orders. Imposing one homogeneous condition at each of the $v$ sign changes produces a nonzero member of that space. Its zero bound forces all $v$ specified zeros to be simple and to exhaust its zeros. One choice of its overall sign then gives a strictly positive integral against $\varphi$, a contradiction. The numerator of $\varphi$ above belongs to a space of dimension $2n$, where $n$ is the number of atoms. It is positive for $y>x_n$ with the nodes in increasing order. We have proved
\begin{equation}
 \#_{\rm mult}\{j_P'=0\}\le 2n-1,\qquad
 \#_{\rm mult}\{j_P=c\}\le 2n\quad(c\in\mathbb R).
 \label{ph:budget}
\end{equation}

Call an even positive-mass candidate \emph{stationary} if it contains both endpoints, its row has a common value $c$ at the nodes, and $j_P'=0$ at every interior node. Its common value equals $I(P)$. For such a candidate define the center test
\begin{equation}
 E=\begin{cases}
 j_P(0)-c,& n\text{ even},\\
 j_P''(0),& n\text{ odd}.
 \end{cases}
 \label{ph:test}
\end{equation}
\begin{lemma}\label{ph:classification}
A stationary candidate achieves capacity if and only if $E\le0$. For $E<0$ its only contacts are its occupied nodes and all interior contacts are nondegenerate maxima. At $E=0$, an even candidate has one additional, unused nondegenerate maximum at zero. An odd candidate has a quartic maximum at its occupied center, with $j_P^{(4)}(0)<0$. Every other interior contact in either case is an occupied nondegenerate maximum.
\end{lemma}
\begin{proof}
Divide $j_P-c$ by
\[
 (x^2-A^2)\prod_{0<x_i<A}(x^2-x_i^2)^2
 \begin{cases}1,&n\text{ even},\\ x^2,&n\text{ odd}.\end{cases}
\]
The prescribed zeros give removable singularities. The even quotient is positive at $A$ by the endpoint slope, and its value at zero has the sign of $-E$. The divisor has degree $2n-2$, so the quotient has at most two more real zeros with multiplicity by \eqref{ph:budget}. If it is positive at zero and at $A$, a sign change and return in $(0,A)$ would use four zeros after reflection. An interior tangency to zero would also use four. If its value at zero vanishes, the center uses both remaining zeros. Hence $E\le0$ forces strict positivity of the quotient on $(0,A]$, with exactly a double zero at the origin when $E=0$. The sign of the divisor gives the required global inequality and all stated multiplicities. A positive $E$ violates the inequality at or near the center.
\end{proof}

\subsection{The crossing direction}

At a critical input, namely an optimum where $E=0$, we first continue the stationary candidate with the original number of atoms. Let $\dot p_i,\dot x_i$ be any affine perturbation of these coordinates at fixed $A$, with $\sum_i\dot p_i=0$ and both endpoint velocities zero. The negative Hessian of $I$ at a stationary candidate is
\begin{equation}
 \int\frac{\dot q^2}{q}\,d\gamma
  -\sum_{-A<x_i<A}p_i j_P''(x_i)\dot x_i^2 ,
 \qquad
 \dot q=\sum_i\big[\dot p_i+p_i\dot x_i(y-x_i)\big]\ell_{x_i}.
 \label{ph:hessian}
\end{equation}
This follows by differentiating the first variation. The mixed terms $2\dot p_i\dot x_i j_P'(x_i)$ vanish by stationarity. At an optimum the sum with the displayed minus sign is nonnegative. The Gram term is positive definite by independence of the exponential polynomials. Consequently, on the subspace of even inputs, the stationarity system for the independent coordinates—namely the positive interior node locations $0<x_{j_1}<\cdots<x_{j_m}<A$ and the independent masses (all positive interior masses, together with $p_0=P\{0\}$ when $n$ is odd, with the endpoint mass $p_n=P\{A\}$ determined by normalization) matching the equations $j_P(x_i)-j_P(A)=0$ and $j_P'(x_i)=0$—has an invertible Jacobian.

We record the local real analyticity of the objective in these finite-dimensional coordinates, including the transition coordinates of Section~2.3. In likelihood coordinates,
\[
 I(P)=\tfrac12\sum_i p_i x_i^2-\int q\log q\,d\gamma .
\]
At the real base point, $p_1=p_n>0$ and all interior nodes are strictly separated from $\pm A$. Choose a small connected complex neighborhood $\Omega$ of the base parameters on which $\operatorname{Re} p_n>0$, $\operatorname{Re} p_1>0$, and the real parts of the nodes stay separated by at least $\delta_0>0$. Then there exists $Y_0>0$ such that for all $y\ge Y_0$ and all parameters in $\Omega$, $|q(y)/(p_n\ell_A(y))-1|\le 1/2$, and similarly $|q(y)/(p_1\ell_{-A}(y))-1|\le 1/2$ for $y\le -Y_0$. Thus the tail branches $\log q(y)=\log(p_n\ell_A(y))+\log(q(y)/(p_n\ell_A(y)))$ ($y\ge Y_0$) and its left-tail counterpart ($y\le -Y_0$) are single-valued and holomorphic on $\Omega$ with $|\log q(y)|\le C(1+|y|)$. On the compact interval $[-Y_0,Y_0]$, $q(y)>0$ at the real base point; shrinking $\Omega$ ensures $\operatorname{Re} q(y)>0$ uniformly on $[-Y_0,Y_0]\times\Omega$, so the principal branch of $\log q(y)$ is holomorphic there and coincides with the two tail branches at $\pm Y_0$ by connectedness of $\Omega$ and agreement at the real base point. Since $|q\log q|\le C(1+|y|)e^{C|y|}$ uniformly on $\Omega$, Morera's theorem and Fubini give holomorphicity of $I(P)$ on $\Omega$. The same argument applies when a small signed center mass $r$ is added and when a central pair is parameterized by its squared radius $r$: its average likelihood $e^{-r/2}\cosh(\sqrt r\,y)$ is entire in $r$ with growth at most $C e^{\sqrt{|r|}|y|}$, so taking $|r|$ small preserves endpoint dominance on both tails. By the holomorphic implicit function theorem, the old stationary law continues analytically in $A$, with common occupied height $c=c(A)$.

Fix a critical amplitude for the rest of this subsection and write $j=j_P$, $D=j'(A)>0$ and $p_E=P\{A\}=P\{-A\}$. We prove that the derivative of \eqref{ph:test} along the old chart is strictly positive. An ordered pair $(z,l)$ in a row or column list means evaluation of the $l$th derivative in that kernel variable at $z$. Let $\mathcal S$ list the values at all $n$ occupied nodes, supplemented at each interior node by its first derivative. Sort by position and then derivative order. Set $G=K(\mathcal S,\mathcal S)$ and define the positive semidefinite diagonal matrix $\Lambda$ by its entries $-j''(x_i)/p_i$ on the interior first derivatives, zero elsewhere. Write $D_L=(-A,1)$, $D_R=(A,1)$, and let $e_L,e_R$ be the coordinate vectors for the endpoint values. For $0\le s\le1$, solve
\begin{align}
 (G+s\Lambda)b
 &=sD(e_L+e_R)-p_E\big[K(\mathcal S,D_R)-K(\mathcal S,D_L)\big],
 \nonumber\\
 U_s(x)&=K(x,\mathcal S)b+p_E\big[K(x,D_R)-K(x,D_L)\big].
 \label{ph:homotopy}
\end{align}
The matrix $G$ is positive definite by the same independence argument. Write the first-derivative coordinates of $b$ as $p_i u_i$ and set $u_1=-1$, $u_n=1$. Uniqueness and reflection symmetry give an even $U_s$ and antisymmetric $u_i$. Equation \eqref{ph:homotopy} gives
\[
 U_s(\pm A)=sD,\qquad U_s(x_i)=0,\qquad
 U_s'(x_i)=s j''(x_i)u_i\quad(-A<x_i<A).
\]
At $s=1$, differentiation in amplitude along the old chart gives
\[
 U_1(x)=\int \ell_x\dot q/q\,d\gamma+\dot c .
\]
Indeed the derivatives of the old equal heights give the value conditions, differentiation of each interior stationarity condition gives the derivative conditions, and the constant $\dot c$ is represented by the occupied value columns by \eqref{ph:translation}. Thus the resulting coefficients solve \eqref{ph:homotopy}. Put $k=0$ for an unused center and $k=2$ for a quartic center. Then $E'=-U_1^{(k)}(0)$.

We show that $U_s^{(k)}(0)$ never vanishes. Assume it does at a particular $s$, let $M=\max_i |u_i|\ge1$, and put $F_v=U_s+v j'$. By \eqref{ph:translation} its Gaussian-transform source has numerator
\[
 \sum_i\big[b_{i,0}+p_i(u_i+v)(y-x_i)\big]\ell_{x_i}(y)
\]
and denominator $q$, where $b_{i,0}$ are the value coefficients. For $v>M$ every ordinary occupied interior contact is a downward simple zero, since $F_v'(x_i)=j''(x_i)(su_i+v)<0$. At an unused center the vanishing assumption and evenness also give a downward simple zero. At a quartic center the zero is downward of order three, since $U_s(0)=U_s''(0)=0$ and $v j^{(4)}(0)<0$. The endpoint values are $(s-v)D<0$ and $(s+v)D>0$. There must be another zero between successive downward zeros and one in each of the two outer intervals. In the unused-center case there are $n-1$ simple downward zeros. In the split case there are $n-2$ downward zeros, one of order three. Either total, including the intervening zeros, is at least $2n-1$. Let $v\downarrow M$. Take convergent subsequences of this finite ordered list of roots in $[-A,A]$. When roots coalesce, repeated Rolle and convergence of all derivatives retain their total multiplicity, including at the endpoints. Some $u_i=-M$ by symmetry, so one linear term disappears from the source of $F_M$. The transform bound now gives at most $2n-2$ zeros. Its value at $A$ is $(s+M)D>0$, which excludes the identically zero function and proves the contradiction.

To evaluate the remaining sign at $s=0$, define the interpolation residual
\[
 R(x)=K(x,D_R)-K(x,\mathcal S)G^{-1}K(\mathcal S,D_R).
\]
Reflection gives $U_0^{(k)}(0)=2p_E R^{(k)}(0)$. The Schur complement expresses $\det(G)R^{(k)}(0)$ as the determinant obtained by appending the row $(0,k)$ and column $D_R$ to $G$. We claim that sorted determinants of $K$ are strictly positive whenever each block at one position consists of consecutive derivatives starting at order zero—that is, $K$ is extended totally positive (ETP) in the sense of Karlin \cite[Chapter~1 and Chapter~2]{karlin}. Indeed, $K(x,z)=\int \ell_x(y)\ell_z(y)\,q(y)^{-1}d\gamma(y)$ is the composition of the Gaussian kernel $\ell_x(y)=e^{-x^2/2}e^{xy}$ with itself against the strictly positive measure $q(y)^{-1}d\gamma(y)$. The exponential kernel $e^{xy}$ is strictly ETP \cite[Chapter~1, \S2]{karlin}: for increasing observation points $y_1<\cdots<y_N$, its sorted confluent Gram/evaluation determinant with consecutive derivative blocks is strictly positive (for distinct positions this follows from the exponential-polynomial zero bound and the positive Vandermonde limit as observation points coalesce; taking divided differences as positions coalesce preserves nonnegativity, and the same zero bound rules out vanishing). Multiplying by $e^{-x^2/2}$ and forming successive derivatives acts by lower-triangular row operations with positive diagonal, so $\ell_x(y)$ is likewise strictly ETP. Applying the continuous Cauchy--Binet (basic composition) formula \cite[Chapter~1, \S2]{karlin} integrates the product of two strictly positive evaluation determinants over $y_1<\cdots<y_N$ against $\prod_j q(y_j)^{-1}d\gamma(y_j)$, proving strict positivity of the sorted $K$-determinant.

In the appended matrix the columns are already sorted. Sorting the new row crosses two rows for each positive interior node and one for the right endpoint. At the center the resulting orders are $0$ in the birth case and $0,1,2$ in the split case. The odd permutation yields $R^{(k)}(0)<0$. Continuity in \eqref{ph:homotopy} now proves
\begin{equation}
                         E'>0
 \label{ph:orientation}
\end{equation}
at every critical amplitude, with the derivative taken on the old stationary branch.

\subsection{The new branch and global ordering}

Near a critical amplitude $a$, let $z$ consist of the old independent masses and positions, respecting reflection symmetry. Add a variable $r$. At a birth, $r$ is the new center mass, transferred equally from the two endpoints. At a split, the center mass $p_0$ is distributed equally over $\{-\sqrt r,\sqrt r\}$. Both constructions represent physical inputs for small $r\ge0$. Write $V(A,z,r)$ for the analytic objective in these coordinates. At $(a,z_*,0)$ its full Hessian in $(z,r)$ is negative definite. For a birth the new column in the variation of $q$ includes $\ell_0$, independently of the old columns. For a split it includes $p_0\,\partial_x^2\ell_x|_{x=0}/2$. These enlargements preserve strict Gram positivity. In the split case the term from the second derivative of the coordinate map contributes $p_0 j^{(4)}(0)/12<0$ to $V_{rr}$, since the symmetric average of a smooth row at $\pm\sqrt r$ has expansion $j(0)+r j''(0)/2+r^2j^{(4)}(0)/24+O(r^3)$. The mixed contribution from varying $p_0$ vanishes because $j''(0)=0$. The remaining curvature terms are those of \eqref{ph:hessian}.

Eliminate $z$ by $V_z=0$ and denote the resulting analytic objective by $B(A,r)$. The Schur complement gives $d=-B_{rr}(a,0)>0$. Define $g(A)=B_r(A,0)$. This is $E(A)$ at a birth and $p_0(A)E(A)/2$ at a split. Equation \eqref{ph:orientation} gives $g(a)=0$ and $g'(a)>0$. The solution $r_*(A)$ of $B_r(A,r_*)=0$ is analytic near $a$, vanishes at $a$, and satisfies $r_*'(a)=g'(a)/d$. On the left the old branch satisfies Lemma~\ref{ph:classification}. On the right the new stationary solution has $r_*>0$, with all old masses positive and all nodes distinct. After a birth its occupied center retains negative row curvature, as at the critical input. After a split the even row as a function of $v=x^2$ has strictly negative second derivative in a fixed neighborhood of zero, because its value at criticality is $j^{(4)}(0)/12<0$. At $v=r_*$ the new row is stationary, so its value there is strictly greater than at zero. The appropriate center test in Lemma~\ref{ph:classification} is strictly negative in both cases. The new branch therefore attains capacity. The threshold itself has $n$ occupied nodes and the open phase to its right has $n+1$. At a noncritical amplitude the old analytic chart and its strict center test persist in a neighborhood.

For completeness let $C_{\rm old}(A)=B(A,0)$. An integration by parts at $B_r(A,r_*)=0$ gives
\[
 B(A,r_*)-B(A,0)=-r_*^2\int_0^1 u B_{rr}(A,u r_*)\,du .
\]
Since $r_*/g$ extends analytically across $a$ with value $1/d$, there is a positive analytic $h$ near $a$ with
\begin{equation}
 C(A)=C_{\rm old}(A)+h(A)\max\{g(A),0\}^2,\qquad
 h(a)=\frac{1}{2d}.
 \label{ph:capacity}
\end{equation}
In particular $C'$ is continuous and $C''(a+)-C''(a-)=g'(a)^2/d>0$. The positive newborn mass starts linearly in $A-a$, as does the squared radius of a newly split pair.

To complete the proof of Theorem~\ref{thm:staircase}, note that the equally weighted endpoint pair is optimal for $0<A<1$. Its row satisfies $j''(x)=1-\mathbb E[\operatorname{Var}(X\mid Y=x+Z)]\ge 1-A^2>0$, using $m'(y)=\operatorname{Var}(X\mid Y=y)$, so its equal endpoint values dominate the interval. The local descriptions above show that critical amplitudes have no accumulation point in $(0,\infty)$. They are finite on compact subintervals, constant support count holds between them, and each transition adds exactly one point. Finally, $C(A)\ge \log(2A)-h(Z)$ by taking uniform input and conditioning on $Z$, whereas $C(A)\le\log N(A)$ at the optimum. Thus the count is unbounded and encounters every integer $n\ge2$ in order. For each $n$ the stationary equations with the corresponding equality in \eqref{ph:test} give the unique admissible critical law and amplitude $a_n$. Indeed every such root attains capacity by Lemma~\ref{ph:classification}, and the threshold of each count is unique.
\section{Interior flatness and a first bound on gaps}\label{sec:seed}
We now turn to the proof of Theorem~\ref{thm:count}. The channel noise has fixed standard deviation one throughout this proof. We first obtain an exponential estimate with an unspecified positive constant. A sharp local exponent will be obtained later from the actual occupied gaps.

\begin{lemma}\label{lem:seed}
There are absolute constants \(c,C>0\) with the following properties for \(A\ge1\). Recall \(F=H\mu_A=1+\delta\) and set \(d_A(y)=\operatorname{dist}(y,I_A)\). The total variation of \(\nu_A\) on every unit interval is bounded by \(C\), and
\[
  F(y)\le C e^{-d_A(y)^2/4},\qquad
  |\log F(y)|+|U(y)|\le C(1+d_A(y)^2).
\]
For \(z\in I_A\), with physical depth \(s=A-|z|\),
\begin{equation}\label{eq:seed}
   |\delta(z)|\le C e^{-c s^{2/3}} .
\end{equation}
Every pair of consecutive atoms with midpoint of depth \(s\) has spacing at most \(C(1+s)^{-1/3}\), and \(M_A=2A+O(1)\).
\end{lemma}

\begin{proof}
\emph{Bounds at the noise scale.} If a unit interval has \(\mu_A\)-mass \(m>0\), fix an atom \(t\) in it. Then \(F(y)\ge m(2\pi)^{-1/2}\exp(-(|y-t|+1)^2/2)\). Integrating its logarithm against \(\phi(y-t)\) and using \(U(t)=0\) bounds \(m\) by an absolute constant. Gaussian tails summed over unit intervals now give \(F(y)\le C e^{-d_A(y)^2/4}\) and \(\|F'\|_\infty\le C\). For \(t\in I_A\), Jensen's inequality gives \(HF(t)\ge e^{U(t)}\ge1\). In \(HF=\phi_{\sqrt2}*\mu_A\) the contribution from \(|y-t|>R\) is uniformly smaller than \(1/2\) for some fixed \(R\). Hence \(\mu_A([t-R,t+R])\ge c\). At any \(y\) use this mass at the closest point of \(I_A\) to \(y\) to obtain a lower Gaussian bound for \(F\). The two bounds on \(\log F\) give the asserted bound on \(U\). They also give \(U(A+b)\le-1\) for all \(b\) larger than an absolute constant, by integrating \(\log F\le\log C-d_A^2/4\).

\emph{Moving a Gaussian weight through the convolution.} To convert the contact inequality into a localized \(L^2\) bound on \(\delta\), we commute a broad Gaussian weight through \(H\). For a signed measure \(\nu\) of uniformly bounded variation on unit intervals, set \(w(y)=\exp(-(y-z)^2/(2W^2))\). For every \(\theta>0\) and all sufficiently large \(W\) we claim that
\begin{equation}\label{eq:seed-commute}
 \|w^{-1/2}H(w\nu)-w^{1/2}H\nu\|_2
 \le\theta\|w^{1/2}H\nu\|_2+C_\theta e^{-c_\theta W}.
\end{equation}
The constants are uniform in \(z\). Translate \(z\) to zero. Interpolate with \(G_t=w^{1/2-t}H(w^t\nu)\), \(0\le t\le1\). Its integral kernel is
\[
 (2\pi)^{-1/2}\exp[-(a y^2-2xy+q x^2)/2],\qquad
 a=1+(1/2-t)/W^2,\quad q=1+t/W^2 .
\]
Here \(a,q\asymp1\) and \(a q-1\asymp W^{-2}\), uniformly in \(t\). Completing the square in \(y\) and taking its Fourier transform gives \(|\widehat G_t(\xi)|\le CW e^{-c\xi^2}\). Completing it in \(x\) instead gives
\[
 |G_t(y)|+|G_t'(y)|
   \le C(1+|y|/W^2)e^{-cy^2/W^2}.
\]
Both estimates follow by summing Gaussian bounds over unit intervals. Choose a fixed \(0<r<1\), and put \(\xi_0=r\sqrt W\), \(T=r W^{3/2}\). By Plancherel, splitting \(\int|\xi|^{2j}|\widehat G_t(\xi)|^2\,d\xi\) at \(|\xi|=\xi_0\) and using \(\xi_0^2=r^2 W\) gives \(\|G_t^{(j)}\|_2\le \xi_0^j\|G_t\|_2+E_r\) for \(j=1,2\), where \(E_r=C_r e^{-c_r W}\) (with constants that may change after absorbing polynomial factors in \(W\)). Similarly, splitting \(\int y^4|G_t|^2\,dy\) and \(\int y^2|G_t'|^2\,dy\) at \(|y|=T\) and using \(T^2/W^2=r^2 W\) controls the physical-space tails outside \([-T,T]\) by \(E_r\), giving
\[
 \|yG_t'\|_2\le T\|G_t'\|_2+E_r\le T\xi_0\|G_t\|_2+E_r,\qquad
 \|y^2G_t\|_2\le T^2\|G_t\|_2+E_r.
\]

Write \(b=(1/2-t)/(2W^2)\). The identity \(H(x^2\eta)=(y^2+1)H\eta+2y(H\eta)' +(H\eta)''\) gives
\[
 \partial_t G_t=-\frac{G_t''+(2+4b)yG_t'
             +(1+2b+(4b^2+4b)y^2)G_t}{2W^2}.
\]
Since \(\xi_0^2/W^2=r^2/W\), \(T\xi_0/W^2=r^2\), and \(T^2/W^2=r^2 W\) (multiplied by \(4b^2+4b=O(W^{-2})\)), the preceding norm bounds yield \(\|\partial_t G_t\|_2\le C(r^2+W^{-2})\|G_t\|_2+E_r\). First make \(r\) small, then take \(W\) large. Integrating over \(0\le t\le1\) with Gronwall's inequality proves \eqref{eq:seed-commute}.

\emph{Using optimality in the weighted estimate.} Take \(\nu=\nu_A\), \(B_W=\|\sqrt w\,\delta\|_2\). The contact conditions and Fubini give
\[
 \int \log F\, H(w\nu_A)= -\int wU
       \le \int_{I_A^c} w|U| \le \Delta_W,\qquad
 \Delta_W=C(1+W)^m e^{-s^2/(8W^2)}
\]
for an absolute \(m\) and \(W\ge1\). On \(I_A\) we have \(c\le F\le C\), hence \(|\log F|\le C|\delta|\). Using the polynomial bound on \(\log F\) in the exterior Gaussian tail yields \(\|\sqrt w\log F\|_2\le CB_W+\Delta_W\), after increasing \(C,m\). Since \(0<F\le C\) on the line, \((F-1)\log F\ge c(F-1)^2\). By \eqref{eq:seed-commute} and Cauchy--Schwarz,
\[
 cB_W^2\le \Delta_W+(CB_W+\Delta_W)(\theta B_W+C_\theta e^{-c_\theta W}).
\]
Fix \(\theta\) small enough to absorb its quadratic term. For \(s\) large set \(W=s^{2/3}\). Young's inequality absorbs the terms linear in \(B_W\), giving \(B_W\le C e^{-cs^{2/3}}\). Since \(\delta'\) is uniformly bounded, if \(|\delta(z)|=h\), the weighted square integral over \([z-1,z+1]\) is at least \(c h^2\min(1,h)\). This proves \eqref{eq:seed}. Integrating \(F\) on \(I_A\) and using its exterior tail gives \(M_A=\int F=2A+O(1)\).

\emph{A test inside a genuine gap.} Cauchy--Schwarz and the bound for \(B_W\) give, for real \(t\),
\[
 \left|\int e^{-(y-z)^2/2} e^{it(y-z)}\delta(y)\,dy\right|
       \le C e^{-c s^{2/3}}.
\]
Gaussian integration writes the integral as \(2^{-1/2}e^{-t^2/4}\int e^{-(x-z)^2/4}e^{it(x-z)/2}\,d\nu_A(x)\). Hence the Fourier transform of the input measure in this window is \(O(e^{-c' s^{2/3}})\) on \(|\xi|\le K=k_0s^{1/3}\) for a sufficiently small absolute \(k_0>0\). We use \(\widehat h(\xi)=\int h(u)e^{-i\xi u}\,du\). Choose a nonzero Schwartz function \(h_0\) with smooth Fourier transform supported in \([-1/2,1/2]\). For \(r_0\) sufficiently large, \(P(u)=(r_0^2-u^2)|h_0(u)|^2\) has positive integral and Fourier support in \([-1,1]\). Test with \(e^{-(x-z)^2/4}P(K(x-z))\). By Fourier inversion the integrals against \(\mu_A\) and against Lebesgue measure differ by \(O(\|\widehat P\|_1e^{-c' s^{2/3}})\). The latter integral is \(K^{-1}(\int P+o(1))>0\). Therefore an atom must lie at distance less than \(r_0/K\) from \(z\), as all other locations give a nonpositive test value. Apply this at each gap midpoint. At bounded depth the gap is at most twice the midpoint depth, since the endpoints of the gap lie in \(I_A\).
\end{proof}
\section{Geometry of the support and a coarse density estimate}
\label{geo:sec}

Write \(I=[-A,A]\), \(F=H\mu_A=1+\delta\), and \(U=H\log F\). In this section the support is expressed in the original coordinate \(x\). Thus \(U\geq0\) on \(I\), \(U(x_i)=0\) at every occupied point, and \(U'(x_i)=0\) at every interior occupied point. We first order the physical gaps. We then use a positive quadrature identity to control the number of nodes in a short interval. Its constant when the origin is occupied will distinguish the first admissible slope from the higher ones.

\subsection{Reflections order the gaps}

Denote the positive nodes by \(0<x_1<\dots<x_m=A\) and set \(g_i=x_{i+1}-x_i\) for \(1\leq i<m\).

\begin{lemma}\label{geo:order}
For all sufficiently large \(A\), the gaps \(g_1,\ldots,g_{m-2}\) increase strictly. In addition, \(\mu_A\{x_{i+1}\}>\mu_A\{x_i\}\) for \(2\leq i\leq m-3\).
\end{lemma}

\begin{proof}
For \(0<c<A\) put \(R=A-c\), \(D(r)=U(c+r)-U(c-r)\), and \(\sigma(dr)=\mu_A(c+dr)-\mu_A(c-dr)\) on \(r>0\). Let \(V(\sigma)\) count changes of sign among its ordered nonzero coefficients. Then the number of positive real zeros of \(D\), with multiplicity, satisfies
\begin{equation}\label{geo:variation}
 Z_+(D)\leq V(\sigma).
\end{equation}
Indeed, the odd extension \(\tilde\sigma\) of \(\sigma\) on \(\mathbb R\) has \(2V(\sigma)+1\) sign changes. We track zeros with multiplicity through the three-step composition \(\tilde\sigma\mapsto H\tilde\sigma \mapsto\log F(c+\cdot)-\log F(c-\cdot)\mapsto D\). By variation diminution \cite{karlin}, a Gaussian convolution of a signed source with \(v\) sign changes has at most \(v\) real zeros counted with multiplicity (removing the exterior Gaussian factor gives a bilateral Laplace transform; \(v+1\) zero conditions with multiplicity would force orthogonality to an extended Chebyshev system of dimension \(v+1\) spanned by \(y^j e^{xy}\), yielding a nonzero element with simple zeros at the \(v\) separating points whose sign contradicts orthogonality). Applying this to \(\tilde\sigma\) shows that \(H\tilde\sigma(r)=F(c+r)-F(c-r)\) has at most \(2V(\sigma)+1\) real zeros with multiplicity, hence at most \(2V(\sigma)+1\) sign changes. Multiplying by the strictly positive real-analytic divided difference \(\frac{\log F(c+r)-\log F(c-r)}{F(c+r)-F(c-r)}\) preserves the exact zero set and multiplicities (and therefore the number of sign changes). Applying \(H\) once more shows that \(D\) has at most \(2V(\sigma)+1\) real zeros counted with multiplicity. Since \(D\) is odd and nonzero (injectivity of \(H\) otherwise forces \(\mu_A\) to be symmetric about both \(0\) and \(c\), impossible for compact nonempty support), \(D(0)=0\) uses at least one zero, leaving \(2Z_+(D)\le 2V(\sigma)\) and proving~\eqref{geo:variation}.

Mark every radius \(r\in(0,R)\) where at least one of \(c\pm r\) belongs to \(\operatorname{supp}\mu_A\) (including pairs whose masses cancel). At a mark with \(D(r)\ne0\), only one of \(c\pm r\) can vanish for \(U\); the occupied side determines a single source sign \(\epsilon\in\{+,-\}\) and \(D(r)\) has the opposite sign \(-\epsilon\). Call this a strict mark. At each remaining mark, \(D(r)=0\), so both \(U(c+r)\) and \(U(c-r)\) vanish and are interior minima—this covers both pairs of occupied atoms and the case where one side is occupied and the other is an unoccupied contact (such as the origin at a birth threshold). Every such zero mark satisfies \(D(r)=D'(r)=0\) and contributes at least two zeros of \(D\) with multiplicity, while \(\sigma\) has at most one nonzero coefficient there. Between consecutive strict marks with \(j\) intervening zero marks, \(D\) has at least \(2j+\mathbf 1_{\epsilon_l\ne\epsilon_r}\) zeros, whereas the source has at most \(j+1\) sign changes with the parity prescribed by \(\epsilon_l,\epsilon_r\). The excess of zeros over sign changes on each block is therefore nonnegative; it is at least two if \(j\ge2\) or if \(j=1\) and \(\epsilon_l\ne\epsilon_r\), and for \(j=1\) with \(\epsilon_l=\epsilon_r\) an excess smaller than two requires a nonzero middle coefficient of the opposite sign. Before the first strict mark, \(j\) zero marks alone contribute an excess of at least \(j\).

There is room for at most one unit of excess in this accounting. If \(D(R)<0\), append \(R\) as a strict mark of source sign \(+\); beyond \(R\) all source coefficients are negative, contributing at most one additional sign change and hence an excess allowance of at most one. If \(D(R)=0\), then \(U(2c-A)=0\) is an interior minimum, so \(U'(2c-A)=0\) and \(D'(R)=U'(A)+U'(2c-A)=U'(A)<0\), where \(U'(A)=-j_{P_A}'(A)<0\) since \(j_{P_A}'(A)=A-\mathbb E[\mathbb E(X\mid Y=A+Z)]>0\). Hence \(D(R-\epsilon)>0\) for sufficiently small \(\epsilon>0\). Insert \(R-\epsilon\) as a strict test point with fictitious source sign \(-\): inserting an extra sign can only increase or preserve the total variation \(V\) while leaving \(Z_+(D)\) unchanged, so \(Z_+(D)\le V_{\mathrm{aug}}\) remains valid in the required direction. At and beyond \(R-\epsilon\), all atoms on \((R,\infty)\) have sign \(-\), so there are at most two further sign changes (\(-\to+\) at \(R\) and \(+\to-\) after \(R\)), while \(D(R)=0\) provides one additional zero at \(R\). Thus the net excess budget on \((0,R-\epsilon)\) is again at most \(2-1=1\). The two cases exhaust the possibilities since \(U(A)=0\).

Take \(c=g_i/2\), \(r_0=(x_i+x_{i+1})/2\), \(2\leq i\leq m-3\). The points \(-x_i,x_{i+1}\) give a zero mark at \(r_0\). The first occupied radius inward is at distance \(\min(g_{i-1},g_i)\), from the left side for the first gap and from the right side for the second. If \(x_i\le c\), the left side is met first since \(g_{i-1}<x_i\le g_i/2\). The first occupied radius outward is at distance \(\min(g_i,g_{i+1})\), from the left for the first gap and from the right for the second. Both marks are interior. Ties or a neighboring zero mark would give two consecutive zero marks, which the preceding count excludes. The two neighbors must have the same source sign. Thus
\[
 \operatorname{sgn}(g_i-g_{i-1})
  =\operatorname{sgn}(g_{i+1}-g_i)\in\{-1,1\}.
\]
This forces the indicated gaps to be strictly monotone.

To determine the direction, let \(G\) be the uniform gap bound in Lemma~\ref{lem:seed}. Near the origin that lemma gives \(x_2=O(A^{-1/3})\). At the other end there are only \(O_T(1)\) atoms in \([A-T,A]\) for fixed \(T\). Indeed the real-axis bounds proved with Lemma~\ref{lem:seed} give \(U(A+b)\leq-1\) for fixed sufficiently large \(b\), and \(\lvert U(u+iv)\rvert\leq e^{v^2/2}H|\log F|(u)\) follows from the modulus of the complex Gaussian. Jensen's formula in the disc of radius \(2(T+b+1)\) centered at \(A+b\) bounds the number of zeros in \([A-T,A]\) as asserted. Choose fixed \(D_1>2G+2\). The interval \([A-4D_1,A-2D_1]\) therefore contains a node-free interval of length bounded below. Its containing gap lies among \(g_1,\ldots,g_{m-2}\). The monotonicity must be increasing. For increasing gaps both neighbors of \(r_0\) have negative sign, forcing the coefficient \(\mu_A\{x_{i+1}\}-\mu_A\{x_i\}\) to be positive.
\end{proof}

\subsection{The quadrature determinant}

Use the even positive weight
\[
 w(y)=\frac{\log F(y)}{F(y)-1},\qquad
 v_x(y)=\sqrt{w(y)}\,\phi(y-x),\qquad K(x,t)=\langle v_x,v_t\rangle_{L^2(dy)},
\]
where \(w=1\) at \(F=1\). The real-axis bounds of Lemma~\ref{lem:seed} give \(w(y)\asymp1+\operatorname{dist}(y,I)^2\), uniformly in \(A\geq1\). Since \(w(F-1)=\log F\),
\begin{equation}\label{geo:quad}
 U(x)=\int_{\mathbb R}K(x,t)\,(d\mu_A(t)-dt).
\end{equation}
Every value row at a node and every first derivative row at an interior node thus integrates exactly against \(\mu_A\).

We require a curvature constant strictly larger than \(4/3\) (which will later ensure \(4\pi/\kappa<3\pi\) in Section~\ref{rate:section}, ruling out higher odd multiples of \(\pi\)). Put
\[
 \kappa=4-\frac{1}{1-e^{-1/2}}>4/3 .
\]
To prove \((\log w)''\leq2-\kappa\), write \(\eta=\log F\). For fixed \(y\) take \(X\) from the probability \(\phi(y-x)\,d\mu_A(x)/F(y)\), put \(\xi=X-y\), and let \(m,v\) be its mean and variance. For \(T=\xi+Z\) with an independent standard Gaussian \(Z\) we have \(\mathbb E\eta(y+T)=\mathbb E U(X)=0\) and
\[
 \eta(y+h)=\eta(y)-h^2/2+\log\mathbb E e^{h\xi}.
\]
The entropy variational inequality at \(h=T\), using the conditional law of \(\xi\) given \(T\), gives \(\mathbb E_T\log\mathbb E_\xi e^{T\xi}\geq\mathbb E(T\xi)-I(\xi;T)\). The inner expectation on the left uses the marginal law of \(\xi\). The Gaussian entropy bound \(I(\xi;T)\leq\frac12\log(1+v)\) yields \(\eta(y)\leq[1-m^2-v+\log(1+v)]/2\leq1/2\). Now \(\log w=\Psi(\eta)=-\log\int_0^1e^{t\eta}\,dt\), so \(\Psi''\leq0\) and \(0\leq-\Psi'(\eta)\leq-\Psi'(1/2)=(1-e^{-1/2})^{-1}-2\). Since \(\eta''=v-1\geq-1\), the desired curvature bound follows.

We first isolate the heat-kernel curvature and reflection identities in the two Weyl chambers \(D_A=\{u_1<\cdots<u_r\}\) (type~\(A\)) and \(D_D=\{|u_1|<u_2<\cdots<u_r\}\) (type~\(D\), understood as \(\mathbb R\) when \(r=1\)).

\begin{lemma}[Killed chamber heat kernels]\label{geo:chamber-lem}
Let \(D\) be either \(D_A\) or \(D_D\), and let \(k_t^D(b,u)\) denote the transition density of \(r\)-dimensional Brownian motion killed upon exiting \(D\). For every \(t>0\), \(k_t^D\) is smooth and strictly positive on \(D\times D\), and satisfies
\begin{equation}\label{geo:chamber}
 \nabla_u^2\log k_t^D(b,u)\preceq-t^{-1}\mathrm{Id},\qquad
 \|\nabla_b\nabla_u\log k_t^D(b,u)\|_{\rm op}\leq t^{-1}.
\end{equation}
At \(t=1\), writing \(k_1^D(b,u)=(2\pi)^{-r/2}e^{-(\|b\|^2+\|u\|^2)/2}\psi_D(b,u)\), we have \(\psi_{D_A}(b,u)=\det[e^{b_i u_j}]\) and
\[
 \psi_{D_D}(b,u)=2^{r-1}\bigl(\det[\cosh(b_i u_j)]
                 +\det[\sinh(b_i u_j)]\bigr).
\]
In particular, on \(\{b_1=0\}\times D_D\), \(\det[\sinh(b_i u_j)]\) and all its derivatives tangent to \(\{b_1=0\}\) vanish identically, so \(\psi_{D_D}(b,u)=2^{r-1}\det[\cosh(b_i u_j)]\) satisfies \(\nabla_u^2\log\psi_{D_D}\preceq0\) and \(\|\nabla_u(h\cdot\nabla_b\log\psi_{D_D})\|\le\|h\|\) for every \(h\in\mathbb R^r\) with \(h_1=0\).
\end{lemma}
\begin{proof}
\emph{Reflection formulas and smoothness.} Let \(p_t(b,u)=(2\pi t)^{-r/2}e^{-\|b-u\|^2/(2t)}\) be the free heat kernel. The chamber \(D_A\) is the fundamental Weyl chamber of the symmetric group \(S_r\), and \(D_D\) is the fundamental Weyl chamber of the finite reflection group \(W_D\) generated by coordinate permutations and \emph{even} numbers of sign flips (whose reflecting hyperplanes are \(u_i=\pm u_j\), \(1\le i<j\le r\)). By the reflection principle, \(k_t^D(b,u)=\sum_{w\in W}\det(w)\,p_t(b,wu)\) (for \(W=S_r\) or \(W_D\)), which vanishes on \(\partial D\), satisfies the heat equation, and converges to \(\delta_b\) as \(t\downarrow0\). Since the sum is finite, \(k_t^D\) is smooth on \(D\times D\); strict positivity in \(D\times D\) follows from its probabilistic representation as \(p_t(b,u)\) times the positive survival probability of a Brownian bridge in the open cone \(D\). At \(t=1\), removing \((2\pi)^{-r/2}e^{-(\|b\|^2+\|u\|^2)/2}\) immediately gives \(\psi_{D_A}(b,u)=\det[e^{b_i u_j}]\). For \(D_D\), expand
\[
 S_\pm(b,u)=\sum_{\pi\in S_r}\operatorname{sgn}(\pi)\prod_{i=1}^r
            \bigl(e^{b_i u_{\pi(i)}}\pm e^{-b_i u_{\pi(i)}}\bigr).
\]
Here \(S_+=2^r\det[\cosh(b_i u_j)]\) sums over all sign flips with weight \(+1\), while \(S_-=2^r\det[\sinh(b_i u_j)]\) weights each sign flip by \((-1)^{\#\text{flips}}\). Hence \(\frac12(S_++S_-)=2^{r-1}(\det[\cosh(b_i u_j)]+\det[\sinh(b_i u_j)])\) retains exactly the terms with an even number of sign flips, matching \(\sum_{w\in W_D}\det(w)e^{b\cdot wu}\). At \(b_1=0\), the first row of \([\sinh(b_i u_j)]\) vanishes identically, so \(\det[\sinh(b_i u_j)]=0\) and all directional derivatives with \(h_1=0\) (which hold \(b_1=0\) fixed) vanish identically as well.

\emph{Dyadic approximation and Brascamp--Lieb induction.} For \(N\ge0\), let \(k_{t,N}^D(b,u)\) be \(p_t(b,u)\) times the probability that a Brownian bridge from \(b\) to \(u\) over \([0,t]\) remains in the open convex cone \(D\) at the dyadic times \(j t/2^N\) (\(1\le j<2^N\)). Because the bridge distribution at those times is Gaussian with mean affine in \((b,u)\) and \(D^{2^N-1}\) is convex, Pr\'ekopa's theorem \cite{prekopa} implies that the survival probability is jointly log-concave in \((b,u)\). Multiplying by \(p_t(b,u)\) gives \(\nabla_u^2\log k_{t,N}^D(b,u)\preceq-t^{-1}\mathrm{Id}\) and the same bound in \(b\), for all \(N\ge0\).

We prove \(\|\nabla_b\nabla_u\log k_{t,N}^D(b,u)\|_{\rm op}\le t^{-1}\) by induction on \(N\). For \(N=0\), \(k_{t,0}^D=p_t\) has \(\nabla_b\nabla_u\log p_t=t^{-1}\mathrm{Id}\). For the step \(N\to N+1\) (more generally, composing two grid kernels of durations \(t_1,t_2\) with \(t=t_1+t_2\)),
\[
 k_{t,N+1}^D(b,u)=\int_D k_{t_1,N}^D(b,z)\,k_{t_2,N}^D(z,u)\,dz .
\]
Let \(\pi_{b,u}(dz)\propto k_{t_1,N}^D(b,z)k_{t_2,N}^D(z,u)\,dz\) be the normalized midpoint law on the open convex domain \(D\). By the log-concavity bound above, \(-\nabla_z^2\log\pi_{b,u}\succeq (t_1^{-1}+t_2^{-1})\mathrm{Id}\). Gaussian tails justify differentiating under the integral sign in the open set \(D\times D\), so for any unit vectors \(h,\ell\in\mathbb R^r\),
\[
 h^\top\nabla_b\nabla_u\log k_{t,N+1}^D(b,u)\,\ell
 =\operatorname{Cov}_{\pi_{b,u}}\bigl(f(Z),g(Z)\bigr),
\]
where \(f(z)=h\cdot\nabla_b\log k_{t_1,N}^D(b,z)\) and \(g(z)=\ell\cdot\nabla_u\log k_{t_2,N}^D(z,u)\). By the induction hypothesis, \(\|\nabla_z f(z)\|\le t_1^{-1}\) and \(\|\nabla_z g(z)\|\le t_2^{-1}\) everywhere on \(D\). Applying the Brascamp--Lieb variance inequality \cite{brascamp-lieb} on the convex domain \(D\) to the log-concave density \(\pi_{b,u}\) (whose log-Hessian is bounded above by \(-(t_1^{-1}+t_2^{-1})\mathrm{Id}\)) together with Cauchy--Schwarz yields
\[
 \bigl|\operatorname{Cov}_{\pi_{b,u}}(f,g)\bigr|
 \le\bigl(\operatorname{Var}(f)\operatorname{Var}(g)\bigr)^{1/2}
 \le\frac{1}{t_1^{-1}+t_2^{-1}}\,\frac{1}{t_1}\,\frac{1}{t_2}
 =\frac{1}{t_1+t_2} .
\]

\emph{Passage to the continuous limit.} Because \(\partial D\) is a finite union of hyperplanes, a Brownian bridge starting and ending in \(D\) that hits \(\partial D\) crosses into \(D^c\) almost surely by the strong Markov property, so \(k_{t,N}^D(b,u)\downarrow k_t^D(b,u)\) pointwise on \(D\times D\) as \(N\to\infty\). At each level \(N\), the differential bounds above are equivalent to integrated inequalities on every compact segment and rectangle inside \(D\times D\): midpoint concavity of \(u\mapsto\log k_{t,N}^D(b,u)+\|u\|^2/(2t)\) and the four-point bound
\[
 \bigl|\log k_{t,N}^D(b+\varepsilon_1 h,u+\varepsilon_2\ell)
      -\log k_{t,N}^D(b+\varepsilon_1 h,u)
      -\log k_{t,N}^D(b,u+\varepsilon_2\ell)
      +\log k_{t,N}^D(b,u)\bigr|
 \le t^{-1}\varepsilon_1\varepsilon_2\|h\|\|\ell\|.
\]
These pass verbatim to the pointwise limit \(k_t^D\). Since \(k_t^D\) is smooth and strictly positive on \(D\times D\), dividing by \(\varepsilon_1\varepsilon_2\) and letting \(\varepsilon_1,\varepsilon_2\downarrow0\) recovers~\eqref{geo:chamber}. The final assertions for \(\psi_{D_D}\) at \(b_1=0\) follow by letting \(b_1\to0\) in~\eqref{geo:chamber} along \(h_1=0\).
\end{proof}

Let \(K_+(x,t)=K(x,t)+K(x,-t)\) on the half-line. For sorted lists \(b,c\) of equal length let \(R_+(b,c)\) be the determinant of \(K_+(b_i,c_j)\) divided by the geometric mean of its two diagonal Gram determinants. Repeated coordinates denote successive derivative rows or columns, starting at order zero. In the applications a coordinate at zero occurs at most once in each list.
\begin{lemma}\label{geo:det}
If both lists are strictly positive, or both have a common initial zero, then
\[
 1\geq R_+(b,c)\geq e^{-\|b-c\|^2/\kappa}.
\]
With a common initial zero the lower bound improves to \(e^{-\|b-c\|^2/(2\kappa)}\).
\end{lemma}
\begin{proof}
Consider first strictly increasing lists \(b,c\) (either arbitrary on \(\mathbb R\) for the full-line kernel \(K\), or in \(D_D\) with \(b_1=c_1=0\) for \(K_+\)). Determinant integration (Andr\'eief's identity) writes the kernel determinant, up to factors depending only on \(b\) alone or \(c\) alone, as
\[
 Z(b,c)=\int_D \psi_D(b,u)\psi_D(c,u)e^{-\|u\|^2}\prod_j w(u_j)\,du .
\]
For the full-line kernel \(K\) we use \(D=D_A\) and \(\psi_{D_A}(b,u)=\det[e^{b_i u_j}]\). For \(K_+\) with \(b_1=c_1=0\), folding each Gaussian against the even weight \(w\) yields \(\det[\cosh(b_i u_j)]\det[\cosh(c_i u_j)]\) integrated over \(0<u_1<\cdots<u_r\), and evenness in \(u_1\) extends the integral to \(D=D_D\) up to a constant factor. Since \((\log w)''\le 2-\kappa\) and \(\log\psi_D(b,\cdot)\) is concave by Lemma~\ref{geo:chamber-lem}, the normalized integrand on the convex cone \(D\) has log-Hessian at most \(-\kappa\mathrm{Id}\). Differentiating \(\log Z(b,c)\) once in \(b\) (direction \(h\), with \(h_1=0\) in the \(D_D\) case) and once in \(c\) (direction \(\ell\), with \(\ell_1=0\)) gives the covariance of the two directional scores \(h\cdot\nabla_b\log\psi_D(b,u)\) and \(\ell\cdot\nabla_c\log\psi_D(c,u)\). By Lemma~\ref{geo:chamber-lem}, their \(u\)-gradients have norms at most \(\|h\|\) and \(\|\ell\|\), so Brascamp--Lieb and Cauchy--Schwarz give \(|h^\top\nabla_b\nabla_c\log Z(b,c)\,\ell|\le\|h\|\|\ell\|/\kappa\). Note that
\begin{align*}
 \log R(b,c)
 &=\log Z(b,c)-\tfrac12\log Z(b,b)-\tfrac12\log Z(c,c)\\
 &=-\frac12\int_0^1\!\int_0^1 (b-c)^\top
   \nabla_1\nabla_2\log Z\bigl(b(s),b(t)\bigr)(b-c)\,ds\,dt,
\end{align*}
where \(b(s)=(1-s)b+sc\) stays in the open convex cone \(D\) for all \(s\in[0,1]\). Bounding the integrand by \(\|b-c\|^2/\kappa\) gives \(R(b,c)\ge e^{-\|b-c\|^2/(2\kappa)}\) for both the full-line kernel and the common-zero even kernel. Gram Cauchy--Schwarz gives \(|R|\le1\).

For strictly positive distinct lists \(b,c\), form the reflected full-line lists \(\tilde b=(-b_r,\dots,-b_1,b_1,\dots,b_r)\) and \(\tilde c=(-c_r,\dots,-c_1,c_1,\dots,c_r)\). Since \(w\) is even, changing basis from \(\{v_{\pm t}\}\) to the orthogonal even and odd combinations \(v_t^\pm=(v_t\pm v_{-t})/\sqrt2\) block-diagonalizes the cross Gram matrix into \(K_+\) and \(K_-\) (where \(K_-(x,t)=K(x,t)-K(x,-t)\)), so \(R_{\mathrm{full}}(\tilde b,\tilde c)=R_+(b,c)R_-(b,c)\). Along the straight-line interpolation \(b(s)=(1-s)b+sc\) (which remains strictly increasing and positive for \(s\in[0,1]\)), \(R_{\mathrm{full}}(\tilde b,\tilde b(s))\ge e^{-\|\tilde b-\tilde b(s)\|^2/(2\kappa)}>0\). Since \(R_+(b,b(s))\) and \(R_-(b,b(s))\) are continuous in \(s\), equal \(1\) at \(s=0\), and never vanish, both remain strictly positive for all \(s\in[0,1]\). Since \(R_-(b,c)\le1\) by Gram Cauchy--Schwarz and \(\|\tilde b-\tilde c\|^2=2\|b-c\|^2\), we obtain \(R_+(b,c)\ge R_{\mathrm{full}}(\tilde b,\tilde c)\ge e^{-\|b-c\|^2/\kappa}\).

Finally, for repeated positive positions (derivative blocks), split each repeated coordinate into distinct increasing points separated by \(\varepsilon\downarrow0\). Performing Newton divided differences across each coalescing block multiplies \(\det K_+(b,c)\) by a positive Vandermonde factor \(V(b)V(c)\) and multiplies the two diagonal Gram determinants by \(V(b)^2\) and \(V(c)^2\); thus the Vandermonde factors cancel identically in the normalized ratio \(R_+(b,c)\). The limiting diagonal Gram determinants are strictly positive by linear independence of the distinct exponential polynomials \(\{y^l e^{\pm b_j y}\}\), so the bounds pass to the confluent limit.
\end{proof}

\subsection{An exterior test and local zero counts}

Fix a positive interior node \(a\) and set
\[
 S_a=\sum_{a\leq x_j<A}g_j^2,\qquad
 \beta_A=\begin{cases}1/2,&0\in\operatorname{supp}P_A,\\
                      1,&0\notin\operatorname{supp}P_A.\end{cases}
\]
On the half-line, folding \eqref{geo:quad} gives exact quadrature for the kernel \(K_+\), with mass \(\mu_A\{x\}\) at each positive node and \(\mu_A\{0\}/2\) at the origin. Take a row list \(\mathcal R\) with every positive interior node twice and \(A\) once. Take a column list \(\mathcal C\) with every positive node except \(a\) twice, including \(A\). Adjoin the origin once to both lists when it is occupied. The lists have lengths \(|\mathcal R|=|\mathcal C|+1\). Write \(\mathcal C(t)\) for \(\mathcal C\) with one value column at \(t\) added in order, and set
\[
 D_a(t)=\det[\,K_+(\mathcal R,\mathcal C)\mid K_+(\mathcal R,t)\,].
\]
For \(t>0\) away from the listed positions this is the ordered determinant since the last column crosses only pairs. Lemma~\ref{geo:det} makes it positive. The determinant vanishes at the retained nodes. Expansion down its last column and quadrature for each row as a function of \(t\) give
\begin{equation}\label{geo:quadrature-determinant}
 \int_0^\infty D_a(t)\,dt=\mu_A\{a\}D_a(a).
\end{equation}

The vectors \(v_t^+=(v_t+v_{-t})/\sqrt2\) have Gram kernel \(K_+\). Let \(P_{\mathcal C}(t)\) be the distance of \(v_t^+\) to the span of the vectors and derivatives indexed by \(\mathcal C\). Schur complementation writes \(D_a(t)\) as a fixed positive factor times \(R_+(\mathcal R,\mathcal C(t))P_{\mathcal C}(t)\) for \(t\) outside the retained nodes. For \(t>A\) comparison of the two ordered lists gives
\[
 \|\mathcal R-\mathcal C(t)\|^2=2S_a+(t-A)^2.
\]
Indeed, after the two missing copies of \(a\), each gap up to the wall is crossed twice, followed by the final distance \(t-A\).

Choose \(b>0\) large enough that \(U\leq-1\) throughout \(E=[A+b,A+b+1]\). We claim that \(P_{\mathcal C}(t)\geq c(1+A)^{-C}\) on \(E\), uniformly even if neighboring nodes are arbitrarily close. For this purpose use the entire function
\[
 V(x)=\frac{(x^2-A^2)\,U(x)}{(x-a)^2(x+a)^2}.
\]
The apparent singularities are removable. The numerator has at least double zeros at all occupied points, including both endpoints. On \(E\) we have \(|V(t)|\geq c(1+A)^{-3}\). We exhibit \(q_4\) with \(Hq_4=V\) and \(\|q_4/\sqrt w\|_2\leq C(1+A)^C\). Gaussian integration by parts gives
\[
 (x^2-A^2)U(x)=Hq_0(x),\qquad
 q_0=[(y-\partial_y)^2-A^2]\log F(y).
\]
The first two derivatives of \(\log F\) equal a posterior mean minus \(y\) and a posterior variance minus one, respectively. Thus \(|q_0(y)|\leq C(1+A)^C(1+|y|)^4\). Whenever \(Hq(z)=0\) for \(|z|\leq A\), define
\[
 q_{\rm new}(y)=e^{(y-z)^2/2}
        \int_y^\infty e^{-(v-z)^2/2}q(v)\,dv .
\]
The negative left-tail integral gives the same expression. The equation \((y-z-\partial_y)q_{\rm new}=q\) gives \(Hq_{\rm new}(x)=Hq(x)/(x-z)\). For a polynomial bound of degree \(k\geq1\) in \(|y|\), with a factor polynomial in \(1+A\), the new bound has degree \(k-1\). Indeed outside \(|y|\leq2(A+1)\) the outgoing tail has kernel \(e^{-|y-z|u-u^2/2}\) for \(u\geq0\). Inside this interval the bound follows by integrating against \(e^{-u^2/2}\). Four divisions at \(a,a,-a,-a\) yield \(q_4\) uniformly bounded by \(C(1+A)^C\). Since \(1/w\) has integral \(O(1+A)\), the claimed norm estimate follows. Even symmetrization, followed by division by \(\sqrt2\), represents \(V(x)\) as the inner product of \(v_x^+\) with a vector satisfying the same norm bound. It is orthogonal to the retained slots by the vanishing of \(V,V'\). This proves the lower bound on \(P_{\mathcal C}\) on \(E\).

Restrict the integral in \eqref{geo:quadrature-determinant} to \(E\). Apply the lower bound of Lemma~\ref{geo:det} on \(E\). On the right use \(R_+\leq1\) and \(\mu_A\{a\}\leq C\). The result is
\[
 -\log P_{\mathcal C}(a)\leq (2\beta_A/\kappa) S_a+O(\log(2+A)).
\]
Pair \(v_z^+\) with the unit vector along its real residual at \(a\), extending the pairing holomorphically in \(z\). The resulting entire function \(G_a\) equals \(P_{\mathcal C}(a)\) at \(a\) and has double zeros at the other positive interior nodes. The bound on \(w\) gives
\[
 |G_a(u+iv)|\leq C(1+|u-a|)e^{v^2/2}.
\]
For \(T\geq1\), divide \(G_a(z)\) by \(1-i(z-a)/(2T)\), whose pole in the reciprocal lies below the strip \(|\Im z|<T\). The quotient has supremum at most \(C(1+T)e^{T^2/2}\) there. The strip map \(z\mapsto\tanh(\pi(z-a)/(4T))\) and the disc Blaschke bound now give
\begin{equation}\label{geo:strip-cost}
 2\sum_{\substack{0<x_j<A\\ x_j\ne a}}
 h\!\left(\frac{x_j-a}{T}\right)
 \leq \frac{T^2}{2}+\frac{2\beta_A}{\kappa}S_a
       +O\big(\log(2+A)+\log(1+T)\big),\qquad
 h(v)=\log\coth\!\left(\frac{\pi|v|}{4}\right).
\end{equation}
Here \(h>0\), and \(\int_{\mathbb R}h(v)\,dv=\pi\), by integrating the power series for \(\log((1+e^{-t})/(1-e^{-t}))\).

\subsection{Subsequential density and the slope bound}
\begin{proposition}\label{geo:profile}
For any sequence \(A\to\infty\), a subsequence of the measures
\[
 \rho_A=A^{-4/3}\sum_{x_i>0}\delta_{\,1-x_i/A}
\]
converges weakly on \([0,1]\) to \(p(d)\,dd\), with bounded nondecreasing density and no endpoint atoms. There is an absolute \(c_0>0\) with \(p(d)\geq c_0 d^{1/3}\) almost everywhere. Along a subsequence with odd support size one also has
\begin{equation}\label{geo:odd-cap}
 p(d)^2\leq\frac{1}{2\pi^2\kappa}\int_0^d\frac{du}{p(u)}
 \qquad\text{for almost every }0<d<1 .
\end{equation}
At any interior continuity point \(d\) of \(p\), for nodes whose normalized depths tend to \(d\) and either adjoining gap \(g\),
\[
 A^{1/3}g\longrightarrow\frac1{p(d)},\qquad
 A^{4/3}P_A\{x_i\}\longrightarrow\frac1{2p(d)} .
\]
\end{proposition}
\begin{proof}
Set \(k=A^{1/3}\). By Lemma~\ref{lem:seed}, each positive gap with midpoint depth \(s\) has length \(g\leq C(1+s)^{-1/3}\). On each such gap the physical depth is at most \(2s\). Writing \(g^2=\int_{\rm gap}g\,dx\) shows \(S_a\leq C A^{2/3}\) uniformly. Take \(T=k\) in \eqref{geo:strip-cost}. A positive half-axis interval of length at most \(k\) with an interior occupied point can use it as \(a\). All other positive interior nodes in the interval contribute at least \(2h(1)>0\). Hence every such interval has at most \(Ck^2\) nodes, allowing for the endpoint and the case of no interior node. By covering a macroscopic interval \(J\subset[0,1]\), this gives \(\rho_A(J)\leq C(|J|+A^{-2/3})\). It proves weak compactness and the asserted absolute continuity, including at the endpoints.

Spread the mass \(A^{-4/3}\) of each complete positive gap uniformly over its normalized depth interval. The resulting density there is \(p_A(d)=1/(kg)\), extended by zero on the remaining central interval. Its measure has the same weak limit as \(\rho_A\), since the gaps are uniformly bounded and there is just one unpaired node. By Lemma~\ref{geo:order}, \(p_A\) is eventually nondecreasing on each compact subinterval of \((0,1)\). The limit has a nondecreasing representative, and \(p_A(d_A)\to p(d)\) whenever \(d_A\to d\) and \(p\) is continuous at \(d\), by bounding each value by averages over short fixed intervals on its two sides. Both one-sided values at a gap boundary satisfy this conclusion. The seed bound also gives \(1/p_A(u)\leq C u^{-1/3}\) on complete gaps. In particular \(p(d)\geq c_0 d^{1/3}\) at continuity points. For \(d_a=1-a/A\) one has the exact identity
\[
 k^{-2}S_a=\int_0^{d_a}\frac{du}{p_A(u)} .
\]
For each \(v<1\), all of \([0,v]\) is eventually covered by complete positive gaps up to null sets. Dominated convergence shows that \(k^{-2}S_a-\int_0^{d_a}du/p(u)\to0\) uniformly for \(d_a\leq v\).

Choose now any center \(a\) among nodes with \(d_a\to d\), where \(p\) is continuous. For fixed \(t>0\) take \(T=tk\). In each fixed bounded interval of \((x-a)/T\), all physical gaps are \((1+o(1))/(kp(d))\), uniformly by the preceding continuity result. For compactly supported nonnegative step functions below \(h\), a Riemann sum then bounds the left side of \eqref{geo:strip-cost} divided by \(k^2\) from below in the limit. Omitting the center costs \(o(1)\) for each fixed step function. Approximating \(h\) from below gives the bound \(2\pi t p(d)\). Thus, when the support size is odd, \(\beta_A=1/2\) and
\[
 2\pi t p(d)\leq \frac{t^2}{2}
                  +\frac1{\kappa}\int_0^d\frac{du}{p(u)} .
\]
Choosing \(t=2\pi p(d)\) gives \eqref{geo:odd-cap}.

Finally \(\big|\mu_A(J')-\int_{J'}F(x)\,dx\big|\leq C\) for every interval \(J'\) in physical units. Indeed the smoothed indicator \(H\mathbf1_{J'}\) differs from the indicator by integrable Gaussian tails at the two ends, uniformly under measures with bounded mass on unit intervals. The bulk flatness of Lemma~\ref{lem:seed} gives \(M_A/(2A)\to1\) by integrating over \(I\). On any fixed interior depth interval the limiting input probability equals half its depth length. The atom masses there are ordered by Lemma~\ref{geo:order}. Use their averages over fixed short intervals on either side of \(d\) to bound a mass at depth tending to \(d\). The two limiting normalized counts are the corresponding integrals of \(p\). As the intervals shrink to \(d\) this gives \(A^{4/3}P_A\{x_i\}\to1/(2p(d))\).
\end{proof}
\section{The limiting counting density}\label{rate:section}

We use the depth coordinate \(s=A-x\), with the right endpoint at \(s=0\) and the symmetry center at \(s=A\). Write \(I=[0,2A]\), and use \(\mu,\nu,\delta,U\) for the translated and reflected versions of \(\mu_A,\nu_A,H\nu_A,H\log(1+H\nu_A)\). In particular \(\nu=\mu-ds\) on the full line. Put \(\ell=\log(1+\delta)\). The contact conditions give
\[
 U=H\ell\ge0\quad\text{on }I,\qquad
 U(s_j)=0,\qquad U'(s_j)=0\quad(s_j\in I^\circ)
\]
at occupied nodes, with the value condition also holding at both endpoints. Fix an amplitude subsequence with a limiting one-sided counting density \(p\) as in Proposition~\ref{geo:profile}. We use the left limit of its nondecreasing representative at each \(0<d<1\), so \(p\) is lower semicontinuous. Define
\begin{equation}\label{rate:scales}
 k=A^{1/3},\qquad L=k^2,\qquad Q(d)=2\pi p(d),\qquad B(d)=Q(d)^2 .
\end{equation}
At a continuity point \(d\), every adjacent gap \(g\) whose midpoint has depth \(s/A\to d\) satisfies \(kg\to2\pi/Q(d)\). At a jump, the same gaps satisfy \(\limsup kg\le2\pi/Q(d)\). Indeed, compare them by gap monotonicity with gaps at continuity points \(u<d\), then let \(u\uparrow d\). The exceptional gaps at the endpoints and the center lie outside every fixed compact subinterval of \(0<d<1\) for large \(A\).

\subsection{Decay forced by the double contacts}

Say that a family \(F_A\) has \emph{local decay exponent at least \(b\)} at \(d\) if for each \(\epsilon>0\) there is a fixed open neighborhood of \(d\) on which \(\lvert F_A(s)\rvert\le e^{-(b-\epsilon)L}\) whenever \(s/A\) lies in that neighborhood and \(A\) is sufficiently large along the subsequence. Equivalently, \(\limsup L^{-1}\log|F_A(s_A)|\le-b\) for every \(s_A/A\to d\). We use the Fourier transform \(\widehat f(\xi)=\int e^{-i\xi y}f(y)\,dy\) and its Gaussian-window version
\[
 D_T h(z,\xi)=\int e^{-(y-z)^2/(2T^2)}e^{-i\xi(y-z)}\,h(dy).
\]
A function in this notation is identified with its Lebesgue density. Let \(\phi_\sigma\) be the centered Gaussian density of standard deviation \(\sigma\). Completing the square gives
\begin{equation}\label{rate:window}
 D_T(\phi_\sigma*h)(z,\eta)
 =\frac{T}{V}\exp\!\left(-\frac{\sigma^2 T^2\eta^2}{2V^2}\right)
     D_Vh\!\left(z,\frac{T^2}{V^2}\eta\right),
 \qquad V^2=T^2+\sigma^2 .
\end{equation}

\begin{lemma}\label{rate:decay}
At every \(0<d<1\), the local decay exponents of \(\delta,U,H^2\nu\) are at least \(B(d)/2,B(d),B(d)\), respectively.
\end{lemma}
\begin{proof}
Fix \(d\) and abbreviate \(Q=Q(d)\), \(B=Q^2\). Lemma~\ref{lem:seed} supplies a positive starting exponent for \(\delta\). If \(\delta\) has exponent \(b>0\), so does \(\ell\). We first show that \(U\) has exponent \(b+B/2\). For any real \(z=z_A\) with \(z/A\to d\), fix \(V_1>1\) and \(t>0\), and set \(T=tk\). The holomorphic function \(e^{-(y-z)^2/(2V_1^2)}U(y)\) on \(|\operatorname{Im} y|<T\) has supremum at most
\[
 C\exp\!\left(\frac{1+V_1^{-2}}2 T^2-(b-\epsilon)L\right).
\]
Indeed, \(|U(x+ir)|\le e^{r^2/2}H|\ell|(x)\). Within a sufficiently small fixed multiple of \(A\) about \(z\), the local bound on \(\ell\) applies to the convolution up to a Gaussian tail \(O(e^{-cA^2})\), by its global polynomial growth. Farther away the real Gaussian window absorbs the polynomial growth of \(H|\ell|(x)\) and supplies the same estimate.

The strip map \(y\mapsto\tanh(\pi(y-z)/(4T))\) takes \(z\) to zero. Dividing out the disk Blaschke factors of the double zeros at the interior nodes improves the preceding logarithmic bound for \(|U(z)|\) by subtracting \(2\sum_j h((s_j-z)/T)\), where
\[
 h(v)=\log\coth(\pi|v|/4),\qquad \int_{\mathbb R}h(v)\,dv=\pi .
\]
The integral follows by expanding \(\log\coth u\) in odd powers of \(e^{-2u}\). If \(z\) is a zero the desired bound holds directly. On each fixed compact set of the variable \((s-z)/T\), the maximum gap is at most \((2\pi/Q+o(1))/k\). Approximating \(h\) from below by nonnegative compactly supported step functions consequently gives \(\liminf 2\sum_j h((s_j-z)/T)/(Tk)\ge Q\). Choose \(t=Q/(1+V_1^{-2})\) and let \(V_1\) be sufficiently large for any prescribed strict margin in the exponent. This proves the gain \(B/2\).

We transfer this gain back to \(\delta\). For fixed \(V>1\), use~\eqref{rate:window} forward on \(\delta=H\nu\) and backward on \(U=H\ell\). Since \(|\nu|\) has uniformly bounded mass on unit intervals, these give
\begin{align}
 |D_V\delta(z,\xi)|
   &\le C_V\exp\!\left(-\frac{V^2}{V^2+1}\frac{\xi^2}{2}\right),
       \label{rate:forward}\\
 |D_V\ell(z,\xi)|
   &\le C_V\exp\!\left(-(b+B/2-\epsilon)L
                    +\frac{V^2}{V^2-1}\frac{\xi^2}{2}\right).
       \label{rate:backward}
\end{align}
For the second inequality, use \(T=\sqrt{V^2-1}\) on \(U\). The Gaussian tail outside its local neighborhood is exponentially small in \(A^2\), uniformly in the real frequency. The Taylor bound \(|\delta-\ell|\le C\delta^2\) in that neighborhood also gives \(|D_V(\delta-\ell)|\le C_Ve^{-(2b-\epsilon)L}\) after reducing the initial margins. Invert the windowed Fourier transform at the center \(z\). On \(|\xi|\le Rk\), write \(t'=\xi^2/L\). As \(V\) is chosen large and the margins small, the lower bound on the decay exponent of the integrand approaches, uniformly,
\[
 \max\{t'/2,\min(b+B/2-t'/2,\,2b)\}
 \ \ge\ \min\{(b+B/2)/2,\,2b\}.
\]
The frequency interval has length \(O(k)\). Choose \(R\) large enough to absorb its complement by~\eqref{rate:forward}. Thus, for any prescribed per-step loss \(\epsilon_0>0\), a local exponent \(b\) on an open neighborhood \(N\ni d\) yields the local exponent \(\min(2b,b/2+B/4)-\epsilon_0\) on any smaller concentric neighborhood \(N'\Subset N\) of \(d\). Given any target \(B/2-\eta\) (\(\eta>0\)), starting from the positive exponent \(b_0>0\) supplied by Lemma~\ref{lem:seed}, the exact map \(b\mapsto\min(2b,b/2+B/4)\) exceeds \(B/2-\eta/2\) in a finite number \(M=M(b_0,B,\eta)\) of steps. Choosing \(\epsilon_0=\eta/(4M)\) and shrinking the neighborhood of \(d\) \(M\) times therefore attains exponent \(B/2-\eta\) on a fixed open neighborhood of \(d\). Applying the double-zero gain once more on a further shrunken neighborhood gives exponent \(B\) for \(U\). Finally, \(H^2\nu=U+H(\delta-\ell)\) has the same bound by the local quadratic estimate and the Gaussian tail outside the neighborhood.
\end{proof}

\subsection{A lower energy bound from a gap between atoms}

Let \(v\) be real and globally Lipschitz, with at least linear growth to \(+\infty\) at both ends. For fixed \(V>\sqrt 2\) put
\begin{equation}\label{rate:energy}
 b_A(X)=e^{-Lv(X/A)},\qquad
 \gamma_V(y)=\frac{e^{-y^2/V^2}}{\sqrt{\pi}V},\qquad
 w=\gamma_V*b_A,\qquad E=\int_{\mathbb R}w(y)\delta(y)^2\,dy .
\end{equation}
The logarithmic Lipschitz constant of \(b_A\) is \(O(k^{-1})\). Hence \(w/b_A=1+o(1)\) uniformly on the line for each fixed \(V\).

\begin{lemma}\label{rate:gap}
At each continuity point \(0<u<1\) of \(p\), \(\liminf_{A\to\infty} L^{-1}\log E\ge-v(u)-B(u)\).
\end{lemma}
\begin{proof}
Choose a complete gap of length \(g_A\) whose midpoint has physical depth \(z\) with \(z/A\to u\). Then \(kg_A\to2\pi/Q(u)\). If \(E\le e^{-(v(u)+B(u)+\eta)L}\) along a subsequence for some \(\eta>0\), Cauchy--Schwarz gives, for each fixed \(T>0\),
\[
 \sup_t |D_T\delta(z,t)|
 \le E^{1/2}\left(\int e^{-(y-z)^2/T^2}/w(y)\,dy\right)^{1/2}
 \le C_{T,V}E^{1/2}b_A(z)^{-1/2}.
\]
Choose \(Q(u)<\beta<\sqrt{B(u)+\eta}\), then \(T\) large enough that \((1+T^{-2})\beta^2<B(u)+\eta\). Formula~\eqref{rate:window} now shows that \(\sup_{|\xi|\le\beta k}|D_{\sqrt{1+T^2}}\nu(z,\xi)| \le e^{-cL}\) for some \(c>0\).

For a bandlimited test take \(\widehat h_0(\xi)=\cos(\pi\xi)\mathbf 1_{\{|\xi|\le1/2\}}\) and \(P(y)=(r^2-y^2)|h_0(y)|^2\). Plancherel gives \(\|yh_0\|_2^2=\pi^2\|h_0\|_2^2\), whence \(\int P>0\) for \(r>\pi\). Both \(P\) and \(\widehat P\) are integrable. Indeed, the products \(|h_0|^2,|yh_0|^2\) are integrable with continuous Fourier transforms supported on \([-1,1]\), by the compact supports of \(\widehat h_0\) and its weak first derivative. Choose \(\pi<r<\pi\beta/Q(u)\). Integrating
\[
 e^{-(y-z)^2/(2(1+T^2))}P\big(\beta k(y-z)\big)
\]
against Lebesgue measure gives \((\int P+o(1))/(\beta k)>0\). Replacing Lebesgue measure by \(\mu\) changes this integral by at most \(O(e^{-cL})\), by Fourier inversion on the indicated band. But all occupied nodes are at distance at least \(g_A/2>r/(\beta k)\) from \(z\), where the test is nonpositive. This contradiction proves the assertion.
\end{proof}

\subsection{Simultaneous localization of position and frequency}

\begin{proposition}\label{rate:touch}
Suppose a real \(C^2\) function \(\psi\) touches \(B\) from below at \(d_0\in(0,1)\), so that \(\psi(d_0)=B(d_0)\) and \(\psi\le B\) in a neighborhood. Then
\[
 Q(d_0)\psi'(d_0)\in\pi(2\mathbb Z+1).
\]
\end{proposition}
\begin{proof}
Put \(B_0=B(d_0)\). In~\eqref{rate:energy} choose
\begin{equation}\label{rate:weight}
 v(d)=-\psi'(d_0)(d-d_0)+K\big(\sqrt{1+(d-d_0)^2}-1\big).
\end{equation}
For large enough \(K\), \(v+B\) has its unique minimum \(m=B_0\) at \(d_0\) on \((0,1)\). Locally this follows from the quadratic Taylor lower bound on \(\psi\), and away from \(d_0\) it follows from \(B\ge0\). Fix a compact interval \(J\subset(0,1)\) containing \(d_0\) in its interior. Increasing \(K\) if necessary ensures \(\inf_{\mathbb R\setminus J}v>m+1\). The first two derivatives of \(v\) extend holomorphically and remain bounded in a fixed complex strip. By Lemma~\ref{rate:gap}, applied to continuity points \(u\uparrow d_0\), the left-continuous choice of representative gives
\begin{equation}\label{rate:massfloor}
 \liminf L^{-1}\log E\ge-m .
\end{equation}

\paragraph{Two contact integrals.} For each fixed \(\lambda\in\mathbb R\), define
\[
 {\cal B}_\lambda=\int wH^2\nu\,d\nu
                  +\lambda\int w'(H^2\nu)'\,d\nu .
\]
We claim \(\limsup {\cal B}_\lambda/E\le0\). First substitute \(U\) for \(H^2\nu\). The exact value and derivative conditions and an integration by parts give
\[
 \int_{\mathbb R}(-w+\lambda w'')U\,ds
 +\lambda\sum_{e\in\{0,2A\}}\mu\{e\}w'(e)U'(e).
\]
Since \(|w'|\le Ck^{-1}w,\ |w''|\le Ck^{-2}w\), the part of the integral on \(I\) is nonpositive for all sufficiently large \(A\). The endpoint terms and the integral outside \(I\) are \(o(E)\) by~\eqref{rate:massfloor}, the growth bounds of Lemma~\ref{lem:seed} and the linear tails of \(v\). In particular, \(|U'(e)|\le C\) follows by integrating \(\ell\) against the differentiated Gaussian. Substitution back into the two integrals pairs \(\delta-\ell\) with \(H(w\nu)\) and, up to sign, \(\phi_1'*(w'\nu)\). The logarithmic Lipschitz bound on \(w\) and the unit-interval mass bound on \(|\nu|\) give
\[
 |H(w\nu)/w-\delta|\le C/k,\qquad
 |\phi_1'*(w'\nu)|/w\le C/k .
\]
For the first estimate integrate \(|w(x)/w(y)-1|\le Ck^{-1}|x-y|e^{C|x-y|/k}\) against the Gaussian and \(|\nu|\). The derivative bound gives the second one. On \(s/A\in J\) we have \(\sup|\delta|=o(1)\) and \(|\delta-\ell|\le C\delta^2\), so the substitution costs \(o(E)\). The complementary integral is \(o(E)\) by~\eqref{rate:massfloor} and the weight tails. Thus
\begin{equation}\label{rate:signed}
 \limsup_{A\to\infty}{\cal B}_\lambda/E\le0
 \quad\text{for every fixed }\lambda\in\mathbb R .
\end{equation}

\paragraph{Window representation.} Write \(W=D_V\nu\), \(a=1-V^{-2}>0\) and \(d\Lambda=dX\,d\xi/(2\pi\sqrt{\pi}V)\). Direct Fourier inversion gives
\begin{align}
 E&=\iint S_E(X,\xi)|W(X,\xi)|^2\,d\Lambda,\qquad
 {\cal B}_\lambda=\iint S_\lambda(X,\xi)|W(X,\xi)|^2\,d\Lambda,
       \label{rate:symbols}\\
 S_E(X,\xi)&=\frac{(\phi_{1/\sqrt 2}*b_A)(X)}{\sqrt a}
                         e^{-\xi^2/a}, \nonumber\\
 S_\lambda(X,\xi)&=\operatorname{Re}\int_{\mathbb R}
      \frac{e^{-ah^2/4-i\xi h}}{\sqrt{4\pi}}
      \left[b_A(X+h/2)-\lambda(h/2)b_A'(X+h/2)\right]\,dh .
       \nonumber
\end{align}
Indeed, in the expansion of \(|W|^2\) let \(h=x-x'\) and \(z=(x+x')/2\). The two windows multiply to \(e^{-(z-X)^2/V^2-h^2/(4V^2)}\). Fourier inversion in \(h\), followed by integration in \(X\), therefore gives the symmetric parts of the two kernels \(w(x)\phi_{\sqrt 2}(h)\) and \(w'(x)\phi_{\sqrt 2}'(h)\). The derivative is \(-h\phi_{\sqrt 2}(h)/2\). For the energy,
\[
 \int w(y)\phi_1(y-x)\phi_1(y-x')\,dy
   =\phi_{\sqrt 2}(h)(\phi_{1/\sqrt 2}*w)(z),
\]
which gives the displayed \(S_E\). To justify passing from compactly supported truncations \(\nu_N=\mathbf 1_{[-N,N]}\nu\) to \(\nu\) in~\eqref{rate:symbols}, note first that on the physical side the kernels \(w(x)\phi_{\sqrt2}(x-x')\) and \(w'(x)\phi_{\sqrt2}'(x-x')\) are integrable against \(|\nu|(dx)|\nu|(dx')\) (by the exponential tail decay of \(w\) and the unit-interval mass bound on \(|\nu|\)), so dominated convergence gives \(E(\nu_N)\to E(\nu)\) and \({\cal B}_\lambda(\nu_N)\to{\cal B}_\lambda(\nu)\) as \(N\to\infty\). On the Fourier side, \(W_N=D_V\nu_N\to W=D_V\nu\) pointwise with the uniform bound \(|W_N(X,\xi)|\le C_V\), while \(S_E\) and \(S_\lambda\) belong to \(L^1(d\Lambda)\) by the linear tail growth of \(v\) in \(b_A(X)\) and the frequency decay~\eqref{rate:tail} below; dominated convergence on \(\mathbb R^2\) therefore validates~\eqref{rate:symbols} for \(\nu\).

For any fixed \(R<\infty\), uniformly in \(X\) and \(|\xi|\le Rk\),
\begin{equation}\label{rate:phase}
 \frac{S_\lambda}{S_E}
  =\cos\theta+\lambda\theta\sin\theta+o(1),
 \qquad \theta=\frac{v'(X/A)\xi}{ak}.
\end{equation}
To see this, shift the contour in the \(h\) integral to \(h=g-2i\xi/a\). Completing the square gives a factor \(e^{-\xi^2/a}/\sqrt a\) and leaves an expectation over a real Gaussian \(g\) of variance \(2/a\). On \(|g|\le k^{1/2}\), Taylor expansion gives
\[
 \frac{b_A(X+h/2)}{b_A(X)}=e^{i\theta}(1+o(1)),\qquad
 \frac{b_A'(X+h/2)}{b_A(X+h/2)}
        =-v'(X/A)/k+O(k^{-4}|h|).
\]
The quadratic remainder in the exponent is \(O(k^{-4}|h|^2)\). The first derivative term in the bracket of~\eqref{rate:symbols} thus contributes the multiplier \(-i\lambda\theta\) to \(e^{i\theta}\). For all other \(g\), moving first horizontally and then vertically shows that the modulus of the first ratio is at most \(C_R e^{C|g|/k}\), since the linear term of the vertical expansion is purely imaginary. This bound, also after multiplication by \(1+|h|/k\), controls the Gaussian tails and justifies the contour shift. Finally \((\phi_{1/\sqrt2}*b_A)/b_A=1+o(1)\) uniformly. For \(|\xi|>Rk\), stopping the contour at height \(-2\operatorname{sgn}(\xi)Rk/a\) gives
\begin{equation}\label{rate:tail}
 |S_\lambda(X,\xi)|\le C_{R,V,\lambda}b_A(X)
   \exp\!\left(-R^2L/a-2Rk(|\xi|-Rk)/a\right).
\end{equation}

\paragraph{Concentration.} Fix arbitrary open neighborhoods \(U_x\ni d_0\) (with \(U_x\subset J\)) and \(U_t=(B_0-\eta,B_0+\eta)\) (\(\eta>0\)). We show that there exists a sufficiently large \emph{fixed} \(V\) such that, as \(A\to\infty\), the probability measure \(S_E|W|^2d\Lambda/E\) assigns mass \(1-o(1)\) to \(U_x\times U_t\) in the variables \((X/A,\xi^2/L)\). Set \(a_2=1-2/V^2>0\) and fix \(R>0\) with \(R^2>m-\inf v+2+B_0\). Inverting~\eqref{rate:window} with \(T=\sqrt{V^2-2}\) and \(\sigma=\sqrt2\), the local decay bound of Lemma~\ref{rate:decay} for \(H^2\nu\) (with margin \(\epsilon>0\) on a neighborhood \(\widetilde N_u\ni u\)), together with \(|W|\le C_V\), yields on any smaller concentric neighborhood \(N_u\Subset\widetilde N_u\) (uniformly for every fixed \(V\), since the Gaussian tail outside \(\widetilde N_u\) is \(O(e^{-c A^2})\))
\[
 |W(X,\xi)|\le C_V\min\{1,
                    \exp[-(B(u)-\epsilon)L+\xi^2/a_2]\} .
\]
Hence on \(N_u\times\{t=\xi^2/L\le R^2\}\) the energy density is bounded by \(C_V e^{-L\Psi}\), where
\begin{equation}\label{rate:cost}
 \Psi=v(X/A)+t/a+2(B(u)-\epsilon-t/a_2)_+ .
\end{equation}
As \(V\to\infty\) (so \(a,a_2\to1\)), the function \(t/a+2(B(u)-\epsilon-t/a_2)_+\) converges uniformly on \([0,R^2]\) to \(B(u)-\epsilon+|t-(B(u)-\epsilon)|\ge B(u)-2\epsilon+|t-B(u)|\).

We now fix the neighborhoods and then \(V\) in order:
\begin{enumerate}
\item \emph{Near \(d_0\).} Put \(\epsilon_0=\eta/8\) and choose an open neighborhood \(N_0\subset U_x\) of \(d_0\) such that \(|v(d)-v(d_0)|<\eta/8\) on \(N_0\) and~\eqref{rate:cost} holds on \(N_0\) with \(u=d_0\), \(\epsilon=\epsilon_0\). For \(t\in[0,R^2]\setminus U_t\) we have \(|t-B_0|\ge\eta\), so choosing \(V\ge V_0\) sufficiently large ensures \(\Psi\ge v(d_0)-\eta/8+B_0-\eta/4+\eta-\eta/8=m+\eta/2\) on \(N_0\times([0,R^2]\setminus U_t)\).
\item \emph{Compact remainder \(J\setminus N_0\).} Since \(v+B\) is lower semicontinuous and attains its strict minimum \(m\) on \(J\) only at \(d_0\), \(\delta_1:=\inf_{u\in J\setminus N_0}(v(u)+B(u))-m>0\). For each \(u\in J\setminus N_0\), pick \(N_u\ni u\) on which \(|v(d)-v(u)|<\delta_1/8\) and~\eqref{rate:cost} holds with \(\epsilon=\delta_1/8\). Extract a finite subcover \(N_{u_1},\dots,N_{u_q}\) of \(J\setminus N_0\). Increasing the fixed \(V\ge V_0\) so that the uniform approximation error on \([0,R^2]\) is smaller than \(\delta_1/8\) for all \(1\le j\le q\) gives \(\Psi\ge m+\delta_1/2\) on \((J\setminus N_0)\times[0,R^2]\).
\item \emph{Limit \(A\to\infty\) at fixed \(V\).} With \(V\) now fixed and \(c=\min(\eta/2,\delta_1/2,1)>0\), the excluded part of \(\{X/A\in J,|\xi|\le Rk\}\) contributes at most \(C_V A^2 e^{-(m+c)L}=o(E)\) by~\eqref{rate:massfloor}. Outside \(J\), \(\inf_{\mathbb R\setminus J}v>m+1\) and the linear tails likewise give \(o(E)\). For \(|\xi|>Rk\), the Gaussian bound on \(S_E\) and~\eqref{rate:tail} on \(S_\lambda\) give \(o(E)\) by our choice of \(R\). Formula~\eqref{rate:phase} bounds \(|S_\lambda|/S_E\) on the remaining band, proving concentration and controlling the signed integral on the complement.
\end{enumerate}

Now \(\cos\theta+\lambda\theta\sin\theta\) is even in \(\xi\). If it were positive at \(\theta_0=-\psi'(d_0)Q(d_0)\) for some fixed \(\lambda\), it would be bounded below by a positive constant on sufficiently small prescribed neighborhoods and all sufficiently large \(V\), since \(a\to1\). Keeping such a \(V\) fixed and then letting \(A\to\infty\) would contradict~\eqref{rate:signed}. Hence
\[
 \cos\theta_0+\lambda\theta_0\sin\theta_0\le0
 \qquad\text{for every }\lambda\in\mathbb R .
\]
Varying \(\lambda\) forces \(\theta_0\sin\theta_0=0\), and taking \(\lambda=0\) gives \(\cos\theta_0\le0\). Thus \(\theta_0\) is an odd multiple of \(\pi\), proving the proposition.
\end{proof}

\subsection{Selection of the density and the coefficient}

\begin{proof}[Proof of Theorem~\ref{thm:count}]
Let \(S(d)=\frac23 B(d)^{3/2}\). This nondecreasing, lower-semicontinuous function is strictly positive on \((0,1)\). If a \(C^2\) function \(l\) touches \(S\) from below, then \(\psi=(3l/2)^{2/3}\) touches \(B\) from below locally, with \(l'=Q\psi'\) at contact. Proposition~\ref{rate:touch} places every such slope in \(\pi(2\mathbb Z+1)\).

This slope condition implies concavity. If an interior point were strictly below some chord, a slope \(m'\) arbitrarily close to that of the chord and outside the discrete set would still give a strict inequality between \(S(d)-m'd\) at that point and its values at both endpoints of the chord. Its minimum on the closed interval would then be attained in the interior, providing a lower supporting line of slope \(m'\). Thus \(S\) is concave, continuous and locally absolutely continuous on \((0,1)\). At any differentiability point \(d\), write \(m'=S'(d)\). Minimize \(S(y)-S(d)-m'(y-d)+j(y-d)^2\) on a compact neighborhood of \(d\). The minimizers \(y_j\) converge to \(d\), are eventually interior and satisfy \(j|y_j-d|\to0\), by comparison with the value at \(d\) and differentiability. The corresponding lower supporting parabolas at \(y_j\) have slopes \(m'-2j(y_j-d)\to m'\). The set of allowed slopes is closed, and monotonicity excludes negative ones. In particular, for every limiting profile, \(S'\ge\pi\) almost everywhere. Integrating from any interior \(u>0\), then letting \(u\downarrow0\) and using \(S\ge0\), gives
\begin{equation}\label{rate:universal}
 p(d)\ge c_*d^{1/3},\qquad c_*=\left(\frac{3}{16\pi^2}\right)^{1/3}.
\end{equation}

First take a subsequence for which \(N(A)\) is odd. Apply the coarse integral inequality of Proposition~\ref{geo:profile},
\[
 p(d)^2\le\frac{1}{2\pi^2\kappa}\int_0^d\frac{du}{p(u)},
 \qquad \kappa=4-(1-e^{-1/2})^{-1}>4/3 .
\]
It holds at every interior point by continuity. Together with~\eqref{rate:universal} it implies \(S(d)=O(d)\), so \(S(0+)=0\). By concavity \(m_0=\lim_{d\downarrow0}S(d)/d\) exists, is finite and is positive. Consequently \(p(d)\sim b_0d^{1/3}\) at zero, with \(m_0=(16\pi^3/3)b_0^3\). The integral inequality then gives \(b_0^3\le3/(4\pi^2\kappa)\). In particular,
\[
 S'(d)\le m_0\le4\pi/\kappa<3\pi
\]
at each point of differentiability. The only possible derivative is \(\pi\). Absolute continuity on compact subintervals and the value at zero now give \(S(d)=\pi d\), hence \(p(d)=c_*d^{1/3}\) on \((0,1)\). There is no endpoint concentration by Proposition~\ref{geo:profile}, and at most one occupied point at the symmetry center. Symmetry therefore yields \(N(A)/A^{4/3}\to2\int_0^1p=3c_*/2\) along all odd-count amplitudes.

For an even count \(n=N(A)\) large enough, Theorem~\ref{thm:staircase} gives \(a_{n-1}<A<a_{n+1}\) and \(N(a_{n\pm1})=n\pm1\). Thus
\[
 \frac n{n+1}\frac{N(a_{n+1})}{a_{n+1}^{4/3}}
 \le\frac{N(A)}{A^{4/3}}
 \le\frac n{n-1}\frac{N(a_{n-1})}{a_{n-1}^{4/3}} .
\]
The odd-count limit fixes both sides. For any subsequential profile, equality of its integral with \(\int_0^1c_*d^{1/3}\,dd\) and~\eqref{rate:universal} now imply equality of the densities, first almost everywhere and then everywhere by continuity. Subsequential compactness gives convergence of the full family. Finally, Proposition~\ref{geo:profile} gives, for either adjacent gap \(g_j\) at a node with \(s_j/A\to d\in(0,1)\),
\[
 g_j\sim\frac1{c_*s_j^{1/3}},\qquad
 P_A\{A-s_j\}\sim\frac1{2A c_*s_j^{1/3}} .
\]
Counting from the right endpoint through that node gives rank \(j\sim(3c_*/4)s_j^{4/3}\) by integrating the limiting density.
\end{proof}

\begin{corollary}[Cancellation at a node and mean change of adjacent gaps]
\label{rate:cor-cancellation}
Order the positive nodes from the right endpoint toward the center, with physical depths \(s_j\) and gaps \(g_j=s_{j+1}-s_j\). Let \(p(d)=c_*d^{1/3}\) and \(B(d)=(2\pi p(d))^2\). If \(s_j/A\to d\in(0,1)\), put \(E_j=H(\delta^2)(s_j)\). For every \(\epsilon>0\) and all sufficiently large \(A\),
\begin{equation}\label{rate:node-cancellation}
 \frac{|H\delta(s_j)-E_j/2|
   +|(H\delta)'(s_j)-(H(\delta^2))'(s_j)/2|}{E_j}
 \le \exp[-(B(d)/2-\epsilon)A^{2/3}].
\end{equation}
Both primes are derivatives in physical depth at fixed \(A\). The positive value \(E_j\) normalizes the derivative estimate even when \((H(\delta^2))'(s_j)\) vanishes.

For \(0<u<v<1\) put \(\mathcal J_A=\{j:u\le s_j/A\le v\}\). Then
\begin{equation}\label{rate:mean-change}
 \lim_{A\to\infty}\frac{A^{5/3}}{|\mathcal J_A|}
     \sum_{j\in\mathcal J_A}(g_j-g_{j+1})
 =\frac{1/p(u)-1/p(v)}{\int_u^v p(t)\,dt}.
\end{equation}
After this limit, shrinking \([u,v]\) to \(d\) gives \(- (1/p)'(d)/p(d)=1/(3c_*^2d^{5/3})\).
\end{corollary}
\begin{proof}
The positive kernel and the fact that \(\delta\) approaches \(-1\) at spatial infinity give \(E_j>0\). We first bound it from below on the scale \(L=A^{2/3}\). Take an adjacent gap midpoint \(z\). Then \(|z-s_j|=O(1/k)\), and Cauchy--Schwarz gives
\[
 \sup_t |D_1\delta(z,t)|\le C E_j^{1/2},
 \qquad
 \int_{\mathbb R} e^{-(y-z)^2+(y-s_j)^2/2}\,dy=O(1).
\]
Fix \(C_0>2Q(d)^2\). If \(E_j\le e^{-C_0L}\) along a subsequence, inverting~\eqref{rate:window} at \(T=\sigma=1\) multiplies this window bound by \(\sqrt2\,e^{\xi^2}\). For any \(Q(d)<\beta<\sqrt{C_0/2}\), the input window is then exponentially small on \(|\xi|\le\beta k\). The bandlimited test in Lemma~\ref{rate:gap} contradicts the adjacent gap \(kg_j\to2\pi/Q(d)\). Hence \(E_j\ge e^{-C_0L}\) eventually.

In a sufficiently small fixed neighborhood \(|y-s_j|\le c_d A\), Lemma~\ref{rate:decay} bounds the Taylor remainder \(\lvert\ell-\delta+\delta^2/2\rvert\) by \(C e^{-(B(d)/2-\epsilon/2)L}\delta^2\). The estimate holds on the full sequence by uniqueness of the limiting profile and subsequential compactness. Convolving the remainder against \(\phi_1\) at \(s_j\) therefore supplies a factor \(E_j\). For \(\phi_1'\) there is at most the additional factor \(c_d A\). Both outer tails are \(O(e^{-cA^2})\) by the polynomial growth bound on \(\ell\), so the lower bound on \(E_j\) absorbs them. The two equalities \(H\ell(s_j)=(H\ell)'(s_j)=0\) now give~\eqref{rate:node-cancellation}.

For~\eqref{rate:mean-change}, write \(a=\min\mathcal J_A\), \(b=\max\mathcal J_A\) for large \(A\). The sum telescopes to \(g_a-g_{b+1}\). By Theorem~\ref{thm:count}, \(k g_a\to1/p(u)\), \(k g_{b+1}\to1/p(v)\), and \(|\mathcal J_A|/A^{4/3}\to\int_u^v p\). This proves the stated limit. The subsequent shrinking-interval limit follows by differentiability of \(p\). Convergence for a single adjacent pair would require control of the errors on the smaller scale of that pair's gap difference.
\end{proof}

\section{Half-line equilibrium and all-order capacity asymptotics}
\label{sec:capacity}

We now prove Theorem~\ref{thm:capacity}. Throughout this section we use the depth coordinate \(s=A-x\in[0,2A]\) and the shifted objects \(\tilde\mu_A(E)=\mu_A(A-E)\), \(F_A(y)=(H\tilde\mu_A)(y)=F(A-y)\), and \(U_A(s)=(H\log F_A)(s)=U(A-s)\). By Lemma~\ref{lem:seed}, there exist absolute constants \(c_0,C_0,R_0>0\) such that for all \(A\ge1\): \(\tilde\mu_A([t,t+1])\le C_0\) for all \(t\in\mathbb R\), \(\tilde\mu_A([t-R_0,t+R_0])\ge c_0\) for \(t\in[0,2A]\), \(F_A(y)\le C_0 e^{-\operatorname{dist}(y,[0,2A])^2/4}\), \(c_0\le F_A(y)\le C_0\) on \([0,2A]\), \(|\log F_A(y)|+|U_A(y)|\le C_0(1+\operatorname{dist}(y,[0,2A])^2)\), and \(|F_A(y)-1|\le C_0 e^{-c_0\min(y,2A-y)^{2/3}}\) on \([0,2A]\).

\begin{lemma}[Envelope identity]\label{cap:envelope}
For every \(A>0\),
\begin{equation}\label{cap:eq-envelope}
 M_A'=2\,\tilde\mu_A(\{0\})\,U_A'(0) .
\end{equation}
\end{lemma}
\begin{proof}
By Theorem~\ref{thm:staircase}, \(C\) is continuously differentiable on \((0,\infty)\) and the ordered atom locations and masses of \(P_A\) are real analytic on each open phase \((a_{n-1},a_n)\). On an open phase, differentiating \(C(A)=I(P_A)\) in \(A\) via the first variation \(\delta I=\int j_{P_A}\,d(\delta P)\) and the KKT conditions \(j_{P_A}(x_i)=C(A)\) (with \(\sum_i\dot p_i=0\)) and \(j_{P_A}'(x_i)=0\) at interior atoms gives
\[
 C'(A)=P_A(\{A\})j_{P_A}'(A)-P_A(\{-A\})j_{P_A}'(-A)
      =2\,P_A(\{A\})\,j_{P_A}'(A).
\]
Since \(U_A(s)=C(A)-j_{P_A}(A-s)\) gives \(U_A'(0)=j_{P_A}'(A)\), and \(C(A)=\log(M_A/\sqrt{2\pi e})\) gives \(C'(A)=M_A'/M_A\) with \(\tilde\mu_A(\{0\})=M_A P_A(\{A\})\), equation~\eqref{cap:eq-envelope} holds on every open phase. By the transition parameterization of Section~2.3, both \(P_A(\{A\})\) and \(j_{P_A}'(A)\) (as well as \(M_A'\)) are continuous across each threshold \(a_n\), so~\eqref{cap:eq-envelope} holds for all \(A>0\).
\end{proof}

\begin{lemma}[Uniqueness of the half-line equilibrium]\label{cap:unique}
Suppose \(\mu_1,\mu_2\) are positive Radon measures supported on \([0,\infty)\) with uniformly bounded mass on unit intervals such that \(F_i=H\mu_i\) and \(U_i=H\log F_i\) satisfy \(F_i-1\in L^1([0,\infty))\) and \(U_i\ge0\) on \([0,\infty)\) with \(U_i=0\) on \(\operatorname{supp}\mu_i\). Then \(\mu_1=\mu_2\).
\end{lemma}
\begin{proof}
Since \(\mu_i\) has uniformly bounded mass on unit intervals, \(F_i\) and \(F_i'\) are uniformly bounded on \(\mathbb R\). Together with \(F_i-1\in L^1([0,\infty))\), this implies \(F_i(y)\to1\) as \(y\to+\infty\). In particular \(\mu_i\ne0\), so \(F_i\) is strictly positive and continuous on \(\mathbb R\), giving \(c\le F_i(y)\le C\) on \([0,\infty)\) and \(|\log(F_1/F_2)|\le C(|F_1-1|+|F_2-1|)\in L^1([0,\infty))\). Moreover, for \(y<0\) and \(t\ge0\) we have \((y-t)^2\ge y^2+t^2\), whence \(F_i(y)\le C e^{-y^2/2}\); choosing \(R_i>0\) with \(\mu_i([0,R_i])>0\) also gives \(F_i(y)\ge c e^{-(R_i-y)^2/2}\) for \(y<0\), so \(|\log F_i(y)|\le C(1+y_-^2)\) on \(\mathbb R\) (where \(y_-=\max(-y,0)\)).

For \(R>0\), set \(\chi_R=\mathbf 1_{[0,R]}\). The optimality conditions give
\[
 J_R:=\int_{[0,R]}(U_1-U_2)\,d(\mu_1-\mu_2)
     =-\int_{[0,R]}U_2\,d\mu_1-\int_{[0,R]}U_1\,d\mu_2\le0 .
\]
Because \(\mu_1+\mu_2\) has finite mass on \([0,R]\) and \(|\log(F_1/F_2)(y)|\le C(1+y_-^2)\), Fubini's theorem applies. Writing \(H(\chi_R(\mu_1-\mu_2))=(F_1-F_2)-E_R\) with \(E_R=H((1-\chi_R)(\mu_1-\mu_2))\), both \((F_1-F_2)\log(F_1/F_2)\) and \(E_R\log(F_1/F_2)\) belong to \(L^1(\mathbb R)\) (by the \(L^1([0,\infty))\) bound on \(\log(F_1/F_2)\) and the Gaussian decay of \(F_i,E_R\) on \((-\infty,0]\)), so
\[
 J_R=\int_{\mathbb R}(F_1-F_2)\log\frac{F_1}{F_2}\,dy
     -\int_{\mathbb R}\log\frac{F_1}{F_2}\,E_R\,dy ,
\]
where \(|E_R(y)|\le C\) on \(\mathbb R\) and \(|E_R(y)|\le C e^{-(R-y)^2/4}\) for \(y\le R\). Splitting the error integral at \(y=R/2\) yields
\[
 \left|\int_{\mathbb R}\log\frac{F_1}{F_2}\,E_R\,dy\right|
 \le C\int_{-\infty}^{R/2}(1+y_-^2)e^{-(R-y)^2/4}\,dy
    +C\int_{R/2}^\infty\left|\log\frac{F_1(y)}{F_2(y)}\right|dy
 \longrightarrow 0
\]
as \(R\to\infty\). Thus \(0\le\int_{\mathbb R}(F_1-F_2)\log(F_1/F_2)\,dy\le0\), so \(F_1\equiv F_2\). Since \(\mu_1-\mu_2\) is a tempered measure and \(\widehat\phi(\xi)=e^{-\xi^2/2}>0\) everywhere, injectivity of \(H\) on tempered measures yields \(\mu_1=\mu_2\).
\end{proof}

\begin{proposition}[Existence, structure, and boundary-layer sum rule]
\label{cap:exist}
As \(A\to\infty\), \(\tilde\mu_A\) converges vaguely to the unique half-line equilibrium measure \(\mu_\infty\) of Lemma~\ref{cap:unique}, and \(F_A\to F_\infty=H\mu_\infty\), \(U_A\to U_\infty=H\log F_\infty\) in \(C^\infty_{\mathrm{loc}}(\mathbb R)\). The limit satisfies \(F_\infty(y)\le C_0 e^{-y^2/2}\) for \(y<0\), \(c_0\le F_\infty(y)\le C_0\) and \(|F_\infty(y)-1|\le C_0 e^{-c_0 y^{2/3}}\) for \(y\ge0\), and \(|\log F_\infty(y)|\le C_0(1+y_-^2)\). Moreover, \(\mu_\infty\) is purely atomic with infinite discrete support \(0=s_0<s_1<s_2<\cdots\to\infty\), there exists \(\delta_0>0\) such that neither \(\tilde\mu_A\) (for all sufficiently large \(A\)) nor \(\mu_\infty\) has any atoms in \((0,\delta_0]\), and \(\mu_\infty(\{0\})\,U_\infty'(0)=1\).
\end{proposition}
\begin{proof}
By the uniform unit-interval mass bound of Lemma~\ref{lem:seed}, \(\{\tilde\mu_A\}_{A\ge1}\) is vaguely precompact. Along any convergent subsequence \(\tilde\mu_{A_k}\Rightarrow\mu_\infty\), we have \(\operatorname{supp}\mu_\infty\subset[0,\infty)\), and the Gaussian tails give \(F_{A_k}\to F_\infty=H\mu_\infty\) in \(C^\infty_{\mathrm{loc}}(\mathbb R)\). Passing to the limit in Lemma~\ref{lem:seed} yields the stated pointwise bounds on \(F_\infty\) and \(\log F_\infty\). Dominated convergence gives \(U_{A_k}\to U_\infty=H\log F_\infty\) in \(C^\infty_{\mathrm{loc}}(\mathbb R)\), whence \(U_\infty\ge0\) on \([0,\infty)\). For any \(s\in\operatorname{supp}\mu_\infty\) and \(\varepsilon>0\), vague convergence gives \(\liminf_k\tilde\mu_{A_k}((s-\varepsilon,s+\varepsilon))>0\), so \(U_{A_k}\) vanishes at points approaching \(s\); local uniform convergence then yields \(U_\infty(s)=0\). By Lemma~\ref{cap:unique}, \(\mu_\infty\) is unique and the full family converges as \(A\to\infty\).

Since \(|\log F_\infty(y)|\le C_0(1+y_-^2)\), \(U_\infty\) extends to an entire function; since \(\log F_\infty(y)\le\log C_0-y^2/4\) for \(y<0\) and \(\log F_\infty\le\log C_0\) on \(\mathbb R\), we have \(U_\infty(s)\to-\infty\) as \(s\to-\infty\). Thus \(U_\infty\) is nonconstant and \(\operatorname{supp}\mu_\infty\) is discrete. It is infinite because \(F_\infty(y)\to1\) as \(y\to+\infty\). Set \(m_\infty(y)=\int_0^\infty t\,\phi(y-t)\,d\mu_\infty(t)/F_\infty(y)\). Since \(\mu_\infty((0,\infty))>0\), \(m_\infty(y)>0\) everywhere; moreover \(m_\infty\) is nondecreasing (its derivative is a posterior variance) and \(m_\infty(y)\le C(1+y_+)\) by the bounds on \(F_\infty\) and \(\mu_\infty\). Because \(F_\infty'(y)/F_\infty(y)=m_\infty(y)-y\), differentiating \(U_\infty(s)=\int_{\mathbb R}\phi(y-s)\log F_\infty(y)\,dy\) and integrating by parts gives
\[
 U_\infty'(0)=-\int_{\mathbb R}\phi'(y)\log F_\infty(y)\,dy
              =\int_{\mathbb R}\phi(y)\bigl(m_\infty(y)-y\bigr)\,dy
              =\mathbb E[m_\infty(Z)]>0 .
\]
Since \(U_A(0)=0\) for every \(A>0\), we have \(U_\infty(0)=0\). Because \(U_A'\to U_\infty'\) uniformly on compact sets and \(U_\infty'(0)>0\), there exists \(\delta_0>0\) such that \(U_A'>0\) and \(U_\infty'>0\) on \([0,\delta_0]\) for all large \(A\). Hence \(U_A>0\) and \(U_\infty>0\) on \((0,\delta_0]\), so neither \(\tilde\mu_A\) nor \(\mu_\infty\) has any atoms in \((0,\delta_0]\). Testing vague convergence against a continuous cutoff supported in \((-\delta_0,\delta_0)\) with value \(1\) at \(0\) gives \(\tilde\mu_A(\{0\})\to\mu_\infty(\{0\})\). By Lemma~\ref{cap:envelope}, \(M_A'=2\tilde\mu_A(\{0\})U_A'(0)\to2\mu_\infty(\{0\})U_\infty'(0)\). Since \(M_A/A\to2\) by Lemma~\ref{lem:seed}, integrating \(M_A'\) from \(1\) to \(A\) and dividing by \(A\) gives \(\mu_\infty(\{0\})U_\infty'(0)=1\) (and in particular \(0\in\operatorname{supp}\mu_\infty\)).
\end{proof}

\begin{proposition}[Stretched-exponential \(L^2\) convergence]\label{cap:L2}
Let \(\mu_\infty\) be the half-line equilibrium measure from Proposition~\ref{cap:exist}. There exist absolute constants \(c_1,C_1>0\) such that for all \(A\ge1\),
\begin{equation}\label{cap:eq-L2}
 \int_{-\infty}^A\bigl(F_A(y)-F_\infty(y)\bigr)^2\,dy
 \le C_1 e^{-c_1 A^{2/3}} .
\end{equation}
\end{proposition}
\begin{proof}
Set \(\chi_A=\mathbf 1_{[0,A]}\). Since \(U_A,U_\infty\ge0\) on \([0,A]\) and vanish on their respective supports,
\[
 J_A:=\int_{[0,A]}(U_A-U_\infty)\,d(\tilde\mu_A-\mu_\infty)
     =-\int_{[0,A]}U_\infty\,d\tilde\mu_A
      -\int_{[0,A]}U_A\,d\mu_\infty\le0 .
\]
Applying Fubini's theorem and splitting at \(y=A\), with \(E_A=H((1-\chi_A)(\tilde\mu_A-\mu_\infty))\), rearranges \(J_A\le0\) to
\[
 \int_{-\infty}^A(F_A-F_\infty)\log\frac{F_A}{F_\infty}\,dy
 \le \int_{-\infty}^A\log\frac{F_A}{F_\infty}\,E_A\,dy
    -\int_A^\infty\log\frac{F_A}{F_\infty}\,
     H\bigl(\chi_A(\tilde\mu_A-\mu_\infty)\bigr)\,dy .
\]
For \(y\le A\), \(|E_A(y)|\le C e^{-(A-y)^2/4}\). On \((-\infty,A/2]\), \(|\log(F_A/F_\infty)(y)|\le C(1+y_-^2)\), giving a contribution \(O(e^{-A^2/20})\). On \([A/2,A]\), Lemma~\ref{lem:seed} and Proposition~\ref{cap:exist} give \(|\log(F_A/F_\infty)(y)|\le C e^{-c_0(A/2)^{2/3}}\), so the integral over \([A/2,A]\) is at most \(C e^{-c_0(A/2)^{2/3}}\). Likewise, for \(y\ge A\), \(|H(\chi_A(\tilde\mu_A-\mu_\infty))(y)|\le C e^{-(y-A)^2/4}\); on \([A,3A/2]\) we have \(\min(y,2A-y)\ge A/2\) so \(|\log(F_A/F_\infty)(y)|\le C e^{-c_0(A/2)^{2/3}}\), while on \([3A/2,\infty)\) the tail is \(O(e^{-A^2/20})\). Setting \(c_1=c_0 2^{-2/3}\) gives \(\int_{-\infty}^A(F_A-F_\infty)\log(F_A/F_\infty)\,dy\le C e^{-c_1 A^{2/3}}\). Since \(0<F_A,F_\infty\le C_0\), the bound \((u-v)\log(u/v)\ge C_0^{-1}(u-v)^2\) yields~\eqref{cap:eq-L2}.
\end{proof}

\begin{lemma}[Boundary-force asymptotics]\label{cap:endpoint}
There exist absolute constants \(c',C'>0\) such that for all \(A\ge1\),
\[
 \bigl|\tilde\mu_A(\{0\})\,U_A'(0)-1\bigr|\le C' e^{-c' A^{2/3}} .
\]
\end{lemma}
\begin{proof}
Work in the original symmetric coordinate on \(I_A=[-A,A]\), where \(\mu_A=M_A P_A\), \(F=H\mu_A\), and \(U=H\log F\). Split \(\mu_A=\mu_R+\mu_L\) into its right and left halves supported on \([0,A]\) and \([-A,0]\), assigning half of any central atom \(\mu_A(\{0\})\) to each, and set \(F_R=H\mu_R\) and \(F_L=H\mu_L\), so that \(F=F_R+F_L\). Since \(U'(x)=0\) at every interior atom \(x\in(-A,A)\), \(U'(A)=-U_A'(0)\), and \(\mu_R(\{A\})=\tilde\mu_A(\{0\})\), differentiating \(U=H\log F\) and applying Fubini's theorem (justified by finiteness of \(\mu_R\) and the bound \(|\log F(y)|\le C_0(1+\operatorname{dist}(y,I_A)^2)\) of Lemma~\ref{lem:seed}) give
\[
 \tilde\mu_A(\{0\})\,U_A'(0)
 =-\int_{[0,A]}U'(x)\,d\mu_R(x)
 =\int_{\mathbb R}\bigl(\log F(y)\bigr)\,F_R'(y)\,dy .
\]
Set \(\widetilde P(v)=v\log v-v\) for \(v>0\) with \(\widetilde P(0)=0\), so that \(\widetilde P'(v)=\log v\), \(\widetilde P(1)=-1\), and \(\widetilde P'(1)=0\). Substituting \(F_R'=F'-F_L'\) on \([0,\infty)\) and using \(F(y)\to0\) as \(y\to+\infty\) yields
\[
 \int_{\mathbb R}\bigl(\log F(y)\bigr)\,F_R'(y)\,dy
 =\widetilde P(0)-\widetilde P(F(0))
  +\int_{-\infty}^0\bigl(\log F(y)\bigr)\,F_R'(y)\,dy
  -\int_0^\infty\bigl(\log F(y)\bigr)\,F_L'(y)\,dy .
\]
By Lemma~\ref{lem:seed} at \(z=0\), \(c_0\le F(0)\le C_0\) and \(|F(0)-1|\le C_0 e^{-c_0 A^{2/3}}\), whence \(\widetilde P(0)-\widetilde P(F(0))=1+O((F(0)-1)^2)=1+O(e^{-2c_0 A^{2/3}})\). For \(y\le0\) and \(x\in[0,A]\), summing the uniform unit-interval mass bound on \(\mu_R\) gives \(|F_R'(y)|\le C(1+|y|)e^{-y^2/2}\), and symmetrically \(|F_L'(y)|\le C(1+|y|)e^{-y^2/2}\) for \(y\ge0\). Splitting \(\int_{-\infty}^0(\log F)F_R'\,dy\) at \(y=-A/2\), Lemma~\ref{lem:seed} gives \(|\log F(y)|\le C e^{-c_0(A/2)^{2/3}}\) on \([-A/2,0]\), while on \((-\infty,-A/2]\) the bound \(|\log F(y)|\le C_0(1+y^2)\) against the Gaussian decay of \(F_R'\) contributes \(O(e^{-A^2/10})\). The integral over \([0,\infty)\) involving \(F_L'\) obeys the same estimate by symmetry. Taking \(c'=c_0 2^{-2/3}\) completes the proof.
\end{proof}

\begin{proof}[Proof of Theorem~\ref{thm:capacity}]
Existence, uniqueness, convergence, discreteness, and the boundary-layer sum rule \(\mu_\infty(\{0\})U_\infty'(0)=1\) are established in Proposition~\ref{cap:exist}.

\emph{Capacity and derivative asymptotics.} By reflection symmetry of \(F\) on \([-A,A]\),
\[
 \frac{M_A-2(A+\alpha_*)}{2}
 =\int_{-\infty}^A\bigl(F_A(y)-F_\infty(y)\bigr)\,dy
  -\int_A^\infty\bigl(F_\infty(y)-1\bigr)\,dy .
\]
Split the first integral at \(y=-A\). On \((-\infty,-A]\), Gaussian decay gives \(O(e^{-A^2/4})\). On \([-A,A]\), Cauchy--Schwarz and Proposition~\ref{cap:L2} give \(\sqrt{2A C_1}\,e^{-(c_1/2)A^{2/3}}\). For the second integral, \(|F_\infty(y)-1|\le C_0 e^{-c_0 y^{2/3}}\) gives \(O(A^{1/3}e^{-c_0 A^{2/3}})\). Thus \(M_A=2(A+\alpha_*)+O(e^{-c A^{2/3}})\) for any \(0<c<\min(c_1/2,c_0)\), and taking logarithms in \(C(A)=\log(M_A/\sqrt{2\pi e})\) gives the expansion for \(C(A)\). Combining Lemma~\ref{cap:envelope} and Lemma~\ref{cap:endpoint} yields \(M_A'=2+O(e^{-c' A^{2/3}})\) and hence (reducing \(c'\) if necessary so that \(c'\le c\)) \(C'(A)=M_A'/M_A=(A+\alpha_*)^{-1}+O(e^{-c' A^{2/3}})\).

\emph{Variational characterization and bounds on \(\alpha_*\).} By Proposition~\ref{cap:exist}, \(F_\infty(y)\le C_0 e^{-y^2/4}\) and \(|\log F_\infty(y)|\le C_0(1+y^2)\) for \(y<0\), while \(|\log F_\infty(y)|\le C e^{-c_0 y^{2/3}}\) for \(y\ge0\). Hence \(F_\infty|\log F_\infty|\in L^1(\mathbb R)\), and Fubini's theorem gives
\[
 \int_{\mathbb R}F_\infty(y)\log F_\infty(y)\,dy
 =\int_{[0,\infty)}U_\infty(s)\,d\mu_\infty(s)=0,
\]
whence \(\mathcal B(\mu_\infty)=-\alpha_*\). Now let \(\mu\) be any admissible positive Radon measure on \([0,\infty)\) with uniformly bounded mass on unit intervals and \(\int_0^\infty(F\log F-F+1)\,dy<\infty\) (where \(F=H\mu\)). Then \(F\) is bounded on \(\mathbb R\) with \(F(y)\le C e^{-y^2/2}\) for \(y<0\), so \(F|\log F_\infty|\in L^1(\mathbb R)\) as well. Using the pointwise Bregman identity for both \(v\log v-v+1\) and \(v\log v-v\) yields
\[
 \mathcal B(\mu)-\mathcal B(\mu_\infty)
 =\int_{\mathbb R}(F-F_\infty)\log F_\infty\,dy
  +\int_{\mathbb R}\left(F\log\frac{F}{F_\infty}-F+F_\infty\right)dy .
\]
By Fubini's theorem, the first integral equals \(\int_{[0,\infty)}U_\infty\,d\mu\ge0\), while the second integrand is nonnegative and vanishes identically only when \(F\equiv F_\infty\), i.e., \(\mu=\mu_\infty\) by injectivity of \(H\) on tempered measures. Thus \(\mu_\infty\) is the unique minimizer of \(\mathcal B\) and \(\alpha_*=-\mathcal B(\mu_\infty)=-\min_\mu\mathcal B(\mu)\).

For the upper bound, McKellips' bound \(C(A)\le\log(1+2A/\sqrt{2\pi e})\) \cite{mckellips} gives \(M_A\le2A+\sqrt{2\pi e}\), whence \(\alpha_*\le\sqrt{\pi e/2}\). For the strict lower bound, evaluate \(\mathcal B\) at the admissible uniform measure \(\mu_{\mathrm{unif}}=\mathbf 1_{[0,\infty)}\,dx\), for which \(F=H\mu_{\mathrm{unif}}=\Phi\). Since \(\Phi(-y)=1-\Phi(y)\), we have \(\int_{-\infty}^0\Phi(y)\,dy+\int_0^\infty(\Phi(y)-1)\,dy=0\), and therefore \(\mathcal B(\mu_{\mathrm{unif}})=\int_{\mathbb R}\Phi(y)\log\Phi(y)\,dy=-\alpha_{\mathrm{unif}}\). Because \(\mu_{\mathrm{unif}}\) is absolutely continuous whereas \(\mu_\infty\) is purely atomic, \(\mu_{\mathrm{unif}}\ne\mu_\infty\), and strict minimality immediately gives \(-\alpha_*=\mathcal B(\mu_\infty)<\mathcal B(\mu_{\mathrm{unif}})=-\alpha_{\mathrm{unif}}\), i.e., \(\alpha_*>\alpha_{\mathrm{unif}}\).
\end{proof}

\begin{remark}[Sharp non-perturbative exponent and \(C''\) jumps]\label{cap:rem-np}
Theorem~\ref{thm:capacity} obtains the remainder \(O(e^{-c A^{2/3}})\) with an unspecified constant \(c>0\) from Lemma~\ref{lem:seed}, and does not directly bound the second-derivative jumps \(C''(a_n+)-C''(a_n-)>0\) of Theorem~\ref{thm:staircase}. In the interior \(d\in(0,1)\), Lemma~\ref{rate:decay} and Theorem~\ref{thm:count} give the sharp local decay exponent \(B(d)/2=\frac12(3\pi/2)^{2/3}d^{2/3}\) for \(\delta=F-1\) and \(B(d)=(3\pi/2)^{2/3}d^{2/3}\) for \(U\) (with second-order cancellation of the mean of \(\delta\) in Corollary~\ref{rate:cor-cancellation}). Because the midpoint \(d=1\) lies outside the interior regime and \(M_A-2(A+\alpha_*)\) depends on integrals of \(F_A-F_\infty\) and \(F_\infty-1\), it remains open to determine the sharp non-perturbative exponent—whether governed by the \(\delta\)-scale rate \(\frac12(3\pi/2)^{2/3}\) or enhanced by boundary-layer cancellation toward \((3\pi/2)^{2/3}\)—as well as the precise stretched-exponential decay of \(C''(a_n+)-C''(a_n-)\).
\end{remark}

\section*{Statement on AI Assistance}
The development of the proofs and the drafting of this manuscript were assisted by GPT 6.2 Astra. The authors independently verified all mathematical arguments and take full responsibility for the accuracy and completeness of the paper.

\end{document}